\documentclass[9pt,journal,twocolumn]{IEEEtran}
\usepackage[ruled,lined,nofillcomment,noend]{algorithm2e}
\SetKw{KwInit}{Initialize:}
\SetKw{KwSave}{save}
\SetKw{KwLoad}{load}
\SetKw{KwCalculate}{calculate}
\SetKw{KwInput}{Input Data:}
\SetKw{KwOutput}{Output:}

\usepackage{subfigure}
\usepackage{amsmath,amssymb,physics}
\usepackage{mathrsfs}
\usepackage{latexsym}
\usepackage{psfrag}
\usepackage{graphicx,subfigure}
\usepackage{graphicx}
\usepackage{flafter}
\usepackage{amsmath}
\usepackage{amsfonts}
\usepackage{amssymb}
\usepackage{latexsym}
\usepackage{psfrag}
\usepackage{graphicx,subfigure}
\usepackage{hyperref}
\usepackage{url}
\usepackage{epstopdf}
\usepackage{color}
\usepackage{cite}
\usepackage{mathtools}
\usepackage{mathrsfs}
\usepackage{pifont}
\allowdisplaybreaks

\newtheorem{theorem}{Theorem}
\newtheorem{definition}{Definition}
\newtheorem{corollary}{Corollary}
\newtheorem{example}{Example}
\newtheorem{assumption}{Assumption}

\newtheorem{lemma}{Lemma}
\newtheorem{remark}{Remark}
\newtheorem{proposition}{Proposition}
\newtheorem{problem}{Problem}

\newcommand{\bel}[1]{\begin{eqnarray}\label{#1}}

\newcommand{\be}{\begin{eqnarray}}
\newcommand{\ee}{\end{eqnarray}}

\newcommand{\bac}{\begin{array}{cccccccccccccccccccccccc}}
\newcommand{\ea}{\end{array}}
\newcommand{\bal}{\begin{array}{llllllllllllllllllllllll}}
\newcommand{\bpr}{\begin{proposition}}
\newcommand{\epr}{\end{proposition}}

\newcommand{\bt}{\begin{theorem}}
\newcommand{\et}{\end{theorem}}
\newcommand{\bd}{\begin{definition}\rm}
\newcommand{\ed}{\end{definition}}
\newcommand{\bc}{\begin{corollary}}
\newcommand{\ec}{\end{corollary}}
\newcommand{\bex}{\begin{example}\rm}
\newcommand{\eex}{\end{example}}
\newcommand{\bl}{\begin{lemma}\rm}
\newcommand{\el}{\end{lemma}}
\newcommand{\br}{\begin{remark}\rm}
\newcommand{\er}{\end{remark}}
\newcommand{\bas}{\begin{assumption}\rm}
\newcommand{\eas}{\end{assumption}}
\newcommand{\bp}{\begin{proof}}
\newcommand{\ep}{\end{proof}}
\newcommand{\setParDis}{\setlength{\parskip}{0cm}}

\def\trans{\operatorname{T}}

\setParDis
 
\begin{document}
\title{An Adaptive Learning Control Strategy Based on Observed DoS Attack Data}
\author{
Yifan Sun, \IEEEmembership{Graduate Student Member,~IEEE}, Daniel W. C. Ho, \IEEEmembership{Life Fellow,~IEEE}, and Jianquan Lu, \IEEEmembership{Senior Member,~IEEE}
\thanks{
This work was supported in part by the National Natural Science Foundation of China under Grant 62373105, in part by the Natural Science Foundation of Jiangsu Province under Grant BK20240009, in part by the Jiangsu Provincial Scientific Research Center of Applied Mathematics under Grant BK20233002, and in part by the Research Grants Council of Hong Kong Special Administrative Region under
Grant Nos. GRF  (CityU 11205724 and CityU 11206825).
\textit{(Corresponding Author:
Jianquan Lu)}
}


\thanks{Yifan Sun is with the School of Mathematics, Southeast University, Nanjing 211189, Jiangsu, China (e-mail: yfsun\_xdu@163.com).}
\thanks{Daniel W. C. Ho is with the Department of Mathematics, City University of Hong Kong, Hong Kong SAR, China (e-mail: madaniel@cityu.edu.hk).}
\thanks{Jianquan Lu is with the School of Mathematics, Southeast University, Nanjing 210096, Jiangsu, China (e-mail: jqluma@seu.edu.cn).}
}
 \maketitle
\begin{abstract}
    In this paper, we improve the DoS estimation technique in earlier work (Sun \textit{et al.}, IEEE Trans. Automat. Control 70 (2025) 5052) to provide sharp bounds of attack parameters for security control against DoS attacks. 
    Based on this improved estimation technique, new control designs will be able to adaptively learn control parameters from DoS data,
    thereby maintaining resilience against DoS attacks without leading to
    unnecessarily 
    high control effort. This advantage is illustrated with an application to a classical feedback stabilization problem. Simulation results are also provided to show the improved efficiency.
\end{abstract}

\section{Introduction}
Modern control systems are often built over communication networks \cite{Dorf_Bishop_Modern}, which are vulnerable to cyber-attacks. Such a network-based configuration makes it necessary to consider cyber-security issues in control problems \cite{FBullo_attack_tac2013,FengGang_DoS_TCYB2019,LShi_Optimal_DoS_tac2015}. As one of the biggest cyber-security concerns \cite{Zargar_DoS-Survey_2013}, denial-of-service (DoS) attacks have drawn much attention from the control community in recent years \cite{Persis_DoS_tac2015,YSun_arxiv,NiuMF_DoS_tac2025,YueD_DoS_survey_auto2025}.

In control designs against DoS attacks, a key problem is how to choose appropriate control parameters to dominate the attacks' impact on the system. The choice, according to many existing results \cite{Persis_DoS_tac2015,WXu_distributedDoS_tcyb2020,FengS_MAS_DoS_auto2024,FengS_consensusDoS_TCNS2024}, is not arbitrary and should be dependent on some information about the attacker. For example, when designing the sequence of sampling instants for consensus of multi-agent systems, the sampling rate should be sufficiently high compared to the DoS duration and frequency parameters, see \cite{WXu_distributedDoS_tcyb2020}; these duration and frequency parameters are also relevant to the gain design for feedback stabilization of linear systems, according to \cite{Persis_DoS_tac2015}. Notably, from the perspective of a control designer (who is also a defender in most cases), directly obtaining an attacker's information is impractical at the initial stage. Hence, if control parameters are fixed in advance, then a resilient controller must cover the worst-case attack scenario, which is undesirable when a weak attacker is actually encountered. Therefore,
it is necessary to estimate attackers'
information online based on real-time attack data, and then adaptively change the control parameters accordingly.

Recently, a \textit{DoS estimation} technique \cite{YSun_arxiv} has been developed to address the above estimation problem of DoS attackers' information. More precisely, this new technique can return two real numbers, denoted by $\hat{B}_d (t)$ and $\hat{B}_f (t)$, whose values vary with real-time attacks and converge to upper bounds of the DoS duration and frequency parameters, respectively. Choosing control parameters based on such $\hat{B}_d (t)$ and $\hat{B}_f (t)$, therefore, leads to an \textit{adaptive learning} control system that automatically adjusts itself as attack data change over time. In particular, the resulting controller merely needs to deal with the attack that actually occurs, rather than the worst-case attack scenario. 
Notably, the $\hat{B}_d (t)$ and $\hat{B}_f (t)$, designed in \cite{YSun_arxiv}, are sometimes loose, i.e., they converge to some values much larger than the sharp upper bounds of the attack parameters. This basically means an overestimation of attackers' abilities and can lead to very conservative designs that require much more control effort than necessary. Hence, in order to avoid such unnecessarily high effort (especially when large control signals are not allowed due to input constraints), it is desirable to improve the design in \cite{YSun_arxiv} to obtain a sharp DoS estimation for learning.

Motivated by the discussion above, this paper aims to improve the DoS estimation in \cite{YSun_arxiv} for adaptive learning of control parameters in response to changing attack data.
The present work can be viewed as an extension of the results in \cite{YSun_arxiv} for reducing control effort, and is different from most existing learning-based control designs against DoS attacks \cite{XieX_learning_DoS_TIFS2024,DengC_DoS_Learning_TNN2024,HouZ_learning_periodicDoS_TSMC2022,WuZG_DoS_learning_TNN2023}. More specifically, these existing designs utilize learning techniques to deal with uncertainty about system dynamics, but parameters or patterns of DoS attacks are assumed to be known by defenders. For example, \cite{XieX_learning_DoS_TIFS2024} applied the Q-learning technique to controller design of linear systems with unknown dynamics, where the system was subject to DoS attacks following a known probability distribution; Additionally, \cite{DengC_DoS_Learning_TNN2024} considered DoS attacks with known duration and frequency parameters, under which a data-driven controller was designed for multi-agent systems with unknown nonlinear dynamics. In contrast to these works, the design in this paper will provide an effective way to deal with uncertainty about attack information, which is a crucial aspect of security control from a defender's perspective.

The contributions of this paper are in two aspects. The first contribution is to improve the design in \cite{YSun_arxiv} to obtain a sharp estimation of DoS duration and frequency parameters, see Section \ref{section:Estimation}. Based on this improved DoS estimation technique, systems will be able to learn control parameters adaptively from real-time DoS data, thus maintaining resilience against DoS attacks without always applying the worst-case controller. Moreover, the resulting control effort can be reduced compared with \cite{YSun_arxiv}. 
The improved DoS estimation, therefore, provides a clear guideline for control design against DoS attacks from a defender's perspective, especially when very little attack information is available at the initial stage.

The second contribution of this paper is to address a specific control problem, achieving a clear reduction in control effort based on the improved DoS estimation. More precisely, we consider a feedback stabilization problem and propose a concrete design scheme, see Section \ref{sec:stabilization}, such that the gain and sampling instants can be appropriately chosen in response to changing attack behaviors. Based on our improved estimation, the new control design leads to a significantly lower gain choice as compared to the previous estimation technique in \cite{YSun_arxiv}. In particular, according to the simulation results in Section \ref{sec:Simulation}, the peak value of the control input is clearly reduced, which is beneficial for systems with input constraints. 

\subsubsection*{Notations}
In this paper, $\mathbb{N}_0$ and $\mathbb{N}_+$, respectively, denote the sets of all non-negative integers and all positive integers. $\mathbb{R}$, $\mathbb{R}^n$, and $\mathbb{R}^{n\times m}$, respectively, denote the sets of all real numbers, all $n$-dimensional real vectors, and all $n \times m$ real matrices. For a set $\mathbf{S}$, $\# \mathbf{S}$ denotes its cardinality; If, in addition, $\mathbf{S}$ is a subset of $\mathbb{R}$, then $\inf \mathbf{S}$ and $\sup \mathbf{S}$, respectively, denote its infimum and supremum. For an infinite sequence $\{a_n\}_{n=1}^\infty$, $\limsup_{n \rightarrow \infty} a_n$ and $\liminf_{n \rightarrow \infty} a_n$, respectively, denote its limit supremum and limit infimum \cite{Rudin_MA_mcgraw-hill1976}. For a function $g(t)$, $\dot{g}(t)$ denotes its derivative; $\limsup_{t \rightarrow +\infty} g(t)$ and $\liminf_{t \rightarrow +\infty} g(t)$, respectively, denote its limit supremum and limit infimum. For a vector $x$, $\|x\|$ denotes its $2$-norm. Finally, for square matrices $X$ and $Y$ of the same dimensions, $X > Y$ (respectively, $X\geqslant Y$) denotes that $X-Y$ is positive definite (respectively, positive semi-definite), and $X < Y$ (respectively, $X \leqslant Y$) denotes that $X-Y$ is negative definite (respectively, negative semi-definite).

\section{Improved Estimation of DoS Duration \& Frequency} \label{section:Estimation}

In this section, we introduce the DoS duration and frequency parameters which are crucial attack information for controller design. Then, we formulate the DoS estimation problem.

\subsection{DoS Duration \& Frequency} \label{subsec:duration&frequency}
In order to investigate control designs under DoS attacks, we first need a mathematical model to characterize the attacks from a defender's perspective. In this paper, we borrow the model proposed in \cite{Persis_DoS_tac2015} that restricts DoS attacks in terms of their duration and frequency (we will briefly discuss the advantage of this model later). 
Let us denote by
\begin{align} \label{align:Hn}
    H_n \coloneqq \{h_n\} \cup [h_n, h_n + \tau_n),\; n = 1, 2, \cdots
\end{align}
the $n$-th time interval over which a DoS attack is \textit{on}, and we specify that $h_1 > 0$ and $h_{n+1} > h_n + \tau_n,\,\forall \, n = 1,2,\cdots$, without loss of generality.
We denote by
    $\xi \coloneqq \{H_n\}_{n=1}^\infty$
the sequence of all DoS intervals, and we refer to $\xi$ as a \textit{DoS sequence} hereafter. When $\#\xi = N^\ast < \infty$, we formally denote $\{H_n\}_{n=1}^{\infty} = \{H_n\}_{n=1}^{N^\ast}$ and $[t, h_n] = [t, h_n + \tau_n] = [t, +\infty),\, \forall\,t\geqslant 0,\,\forall\,n > N^\ast$, for notation consistency; Otherwise, when $\xi$ contains infinitely many DoS intervals, we call $\xi$ an \textit{infinite DoS sequence}. 
In addition, we denote by
\begin{align} \label{align:Xi(tau,s)}
    \Xi(\tau,s) \coloneqq [\tau,s] \cap \left( \bigcup_{n=1}^\infty H_n \right)
\end{align}
the subset of $[\tau,s]$ over which the DoS attack is \textit{on}, and by
\begin{align} \label{align:nxi(tau,s)}
    n_\xi (\tau,s) \coloneqq \# \left( \{h_n\}_{n=1}^\infty \cap [\tau,s]
 \right)
\end{align}
the number of DoS \textit{off-to-on} transitions on $[\tau,s]$.

Based on the preparations above, we introduce the following definition of the attack parameters to be estimated.

\begin{definition} \label{def:bounds}
    \textit{(\cite{Persis_DoS_tac2015,HIshii_dos_quantization_tac2020,YSun_arxiv} Duration- \& frequency-bounds)} 
    \begin{itemize}
        \item A constant $B_d \in [0,1]$ is called a bound on the duration ratio (or \textit{duration-bound} \cite{HIshii_dos_quantization_tac2020,YSun_arxiv} in short) of a DoS sequence $\xi$, if there exists an $\eta_d \in (0,+\infty)$ such that
    $\lvert \Xi (0,t) \rvert \leqslant \eta_d + B_d \, t, \, \forall \, t \geqslant 0.$
    Here, 
    $\lvert \cdot \rvert$ denotes the Lebesgue measure.
    We use
    $\mathcal{D} (\xi)$
    to denote the set of all duration-bounds of $\xi$. Notably, $\mathcal{D} (\xi)$ cannot be empty because $1 \in \mathcal{D} (\xi)$.

    \item A constant $B_f \in [0,+\infty)$ is called a \textit{frequency-bound} \cite{HIshii_dos_quantization_tac2020,YSun_arxiv} of $\xi$, if there exists an $\eta_f \in \mathbb{N}_+$ such that
    $n_\xi (0,t) \leqslant \eta_f + B_f \, t, \, \forall \, t \geqslant 0.$
    We use $\mathcal{F} (\xi)$ to denote the set of all frequency-bounds of $\xi$. In particular, if such a $B_f$ does not exist, then we formally denote $\mathcal{F}(\xi) = \emptyset$, $\inf \mathcal{F}(\xi) = +\infty$ and $\sup \mathcal{F}(\xi) = -\infty$.
    \end{itemize}
\end{definition}

From Definition \ref{def:bounds}, we see that duration- and frequency-bounds are asymptotic upper bounds of two attack parameters, namely the time ratio under attacks and the frequency of attack launches, respectively. For example, if $B_d$ is a duration-bound of $\xi$, then we can write
$\frac{\lvert \Xi(0,t) \rvert}{t} \leqslant \frac{\eta_d}{t} + B_d,\quad \forall\, t>0$,
which implies that the attack duration ratio is upper bounded by $B_d$ as $t \rightarrow +\infty$.
Hence, in control problems regarding asymptotic performances (see, e.g., \cite{Persis_DoS_tac2015,WXu_distributedDoS_tcyb2020,FengS_MAS_DoS_auto2024}), duration- and frequency-bounds of DoS attacks are crucial parameters for controller design to dominate the attacks' impact and achieve the desired objectives.
A key advantage of designing controllers based on the duration- and frequency-bounds is to cover more general DoS cases, because no assumption is imposed on the probabilistic distribution or periodicity of attacks.

Notably, in order to determine the values of duration- and frequency-bounds for controller design, one needs to know $\Xi(0,t)$ and $n_\xi (0,t)$ for all $t \geqslant 0$ according to Definition \ref{def:bounds}. From a defender's perspective, however, knowing such attack information is difficult in most practical cases.
To deal with this issue, the recent work \cite{YSun_arxiv} developed a \textit{DoS estimation} technique to obtain the duration- and frequency-bounds based solely on past and current attack behaviors. This technique provides the possibility of learning control parameters adaptively from attack data and, therefore, potentially extends existing control designs to most practical cases. However, estimated duration- and frequency-bounds in \cite{YSun_arxiv} are sometimes loose, and learning based on such loose bounds will require much more control effort than necessary (see our simulation results in Section \ref{sec:Simulation}). Inspired by this point, an important problem arises: How to improve the DoS estimation designed in \cite{YSun_arxiv}, such that sharp bounds of the attack parameters can be obtained for learning to reduce control effort?

\subsection{Formulation of the DoS Estimation Problem}
For analysis, let us formulate the important problem above in a more precise way. First, we need to clarify what an estimation ``based solely on past and current attack data'' is. Denote
\begin{align} \label{align:past_current_data}
    \mathscr{D} (0,t) \coloneqq \bigcup_{s \in [0,t]}\Big\{ \big( s, \Xi(0,s), n_\xi (0,s) \big) \Big\}.
\end{align}
Then, at any time $t\geqslant 0$, $\mathscr{D}(0,t)$ is a dataset that only contains information of past (i.e., for $s \in [0,t)$) and current (i.e., for $s = t$) attack behaviors, and as defenders, we shall design
\begin{align} \label{align:hatBd_abs}
    \hat{B}_d (t) \coloneqq \hat{B}_d (\mathscr{D}(0,t))
\end{align}
and
\begin{align} \label{align:hatBf_abs}
    \hat{B}_f (t) \coloneqq \hat{B}_f (\mathscr{D}(0,t))
\end{align}
as estimated duration- and frequency-bounds, respectively.

Next, we need to clarify when the estimated bounds are ``sharp''. The following proposition is useful for clarification.
\begin{proposition} \label{prop:interior}
    \textit{\cite{YSun_arxiv}} Let $\Omega^\circ$ represent the interior of a set $\Omega$. Then, for any DoS sequence $\xi$, there holds
    $\left[ \mathcal{D}(\xi) \right]^\circ = (\inf \mathcal{D}(\xi), 1)$
    and
    $\left[ \mathcal{F}(\xi) \right]^\circ = (\inf \mathcal{F}(\xi), +\infty)$,
    where $\mathcal{D}(\xi)$ and $\mathcal{F}(\xi)$ are the sets of duration- and frequency-bounds, respectively, as mentioned in Definition \ref{def:bounds}.
\end{proposition}
\begin{proof}
    See \cite[Proposition 1]{YSun_arxiv}. \hfill $\blacksquare$
\end{proof}

According to Proposition \ref{prop:interior}, a sharp duration-bound (respectively, frequency-bound) of $\xi$ is arbitrarily close to $\inf \mathcal{D}(\xi)$ (respectively, $\inf \mathcal{F}(\xi)$). Hence, in order to obtain these sharp bounds, $\hat{B}_d (t)$
and
$\hat{B}_f(t)$ are expected to converge to $\inf \mathcal{D}(\xi)$ and $\inf \mathcal{F}(\xi)$, respectively.
Based on the discussion above, the problem of our interest can be written as follows.
\begin{problem} \label{prob:improved_estimation}
    How to design $\hat{B}_d (t)$ and $\hat{B}_f (t)$ in the form of (\ref{align:hatBd_abs}) and (\ref{align:hatBf_abs}), respectively, such that
    $\lim_{t \rightarrow +\infty} \hat{B}_d (t) = \inf \mathcal{D}(\xi)$
    and
    $\lim_{t \rightarrow +\infty} \hat{B}_f (t) = \inf \mathcal{F}(\xi)$
    can be ensured?
\end{problem}

\subsection{Assumptions on DoS Attacks}
Before addressing Problem \ref{prob:improved_estimation}, it is necessary to impose several assumptions on DoS attacks. First, the attacks should not be too strong and should satisfy the following assumption.
    \begin{assumption} \label{assum:not_edge}
        \textit{\cite{YSun_arxiv}} The DoS sequence $\xi$ satisfies
        \begin{itemize}
            \item[a)] $\limsup_{t \rightarrow +\infty} \frac{\lvert \Xi(0,t)\rvert}{t} < 1$;
            \item[b)] $\limsup_{t \rightarrow +\infty} \frac{n_\xi (0,t)}{t} < +\infty$; 
            \item[c)] A constant $\Gamma <+\infty$ exists such that $\tau_n \leqslant \Gamma$ holds for any $n \in \mathbb{N}_+$, where $\tau_n$ is defined in (\ref{align:Hn}).
        \end{itemize}
    \end{assumption}
    \begin{remark}
        Assumption \ref{assum:not_edge} excludes three extremely powerful attack cases which rarely occur in real networks (see \cite[Definition 3]{YSun_arxiv} for detailed discussion). Addressing these extreme cases may require fundamentally different approaches and, therefore, will not be discussed in this paper.
    \end{remark}

    In addition to Assumption \ref{assum:not_edge}, the following assumptions are also necessary.

    \begin{assumption} \label{assum:bounded_time-varying_d}
    For the DoS sequence $\xi$, there exists a function $\phi_d (h)$ satisfying $\limsup_{h\rightarrow +\infty} \frac{\phi_d (h)}{h} = 0$ and
    $$\Big\lvert 
        \lvert \Xi(t_a, t_a+h) \rvert - \lvert \Xi(t_b, t_b+h) \rvert
        \Big\rvert \leqslant \phi_d (h), \; \forall\,t_a, \, t_b \geqslant 0.$$
\end{assumption}

\begin{assumption} \label{assum:bounded_time-varying_f}
    For the DoS sequence $\xi$, there exists a function $\phi_f (h)$ satisfying $\limsup_{h\rightarrow +\infty} \frac{\phi_f (h)}{h} = 0$ and
    $$\big\lvert 
        n_\xi (t_a, t_a+h) - n_\xi (t_b, t_b+h)
        \big\rvert \leqslant \phi_f (h), \; \forall\,t_a, \, t_b \geqslant 0.$$
\end{assumption}

\begin{remark} \label{remark:justify_A2A3}
Note that Assumptions \ref{assum:bounded_time-varying_d} and \ref{assum:bounded_time-varying_f} are crucial for obtaining sharp bounds of the attack parameters. Examples that can satisfy these assumptions include the random jamming attack in wireless communication networks \cite{random_jamming_2011}, and the selective jamming attack in industrial control systems with a periodic communication schedule \cite{selective_jamming}.
Here, $\phi_d (h)$ and $\phi_f (h)$ characterize the maximum variation in attack behaviors within any time window of length $h$. Such variation is assumed to grow slower than the window length $h$, namely, $\limsup_{h\rightarrow +\infty} \frac{\phi_d (h)}{h} = \limsup_{h\rightarrow +\infty} \frac{\phi_f (h)}{h} = 0$.
Under Assumptions \ref{assum:bounded_time-varying_d} and \ref{assum:bounded_time-varying_f}, any time shift from $t_a$ to $t_b$ has little impact on the time average as long as $h$ is sufficiently large. In this case, if a defender collects attack data from $t = t_a$ to $t = t_a + h$, then the collected data can be used to infer attack behaviors over any other time window, namely $[t_b, t_b + h]$. Under Assumptions \ref{assum:bounded_time-varying_d} and \ref{assum:bounded_time-varying_f}, we can consider average attack behaviors to estimate the corresponding DoS parameters, and the estimates are sharp, as will be shown later. Otherwise, when the assumptions are violated, the data collected over $[t_a, t_a + h]$ might not be sufficient to cover $[t_b, t_b + h]$, and the worst-case behavior should be considered to ensure security, as discussed in \cite{YSun_arxiv}.
\end{remark}

\subsection{Improved Design of DoS Estimation} \label{subsec:improved_estimation}
The following result is given to solve Problem \ref{prob:improved_estimation}.
\begin{theorem} \label{theo:improved_estimation}
    Consider $\hat{B}_d (t)$ and $\hat{B}_f (t)$ in (\ref{align:hatBd_abs}) and (\ref{align:hatBf_abs}), respectively, and let them be designed as follows:
    \begin{align} \label{align:hatBd}
        \hat{B}_d (t) &= \hat{B}_d (\mathscr{D}(0,t)) \nonumber\\
        &\coloneqq
        \left\{
        \begin{array}{ll}
            0, & \forall \, t\in [0,h_1+\tau_1), \\
            \frac{\lvert \Xi(0,h_n + \tau_n) \rvert}{h_n + \tau_n}, & \forall \, t \in [h_n + \tau_n, h_{n+1} + \tau_{n+1})
        \end{array}
        \right.
    \end{align}
    and
    \begin{align} \label{align:hatBf}
        \hat{B}_f (t) &= \hat{B}_f (\mathscr{D}(0,t)) \coloneqq 
        \left\{
        \begin{array}{ll}
            0, & \forall\, t \in [0,h_1), \\
            \frac{n_\xi (0,h_n)}{h_n} & \forall \, t \in [h_n, h_{n+1}).
        \end{array}
        \right.
    \end{align}
    Here, the notations $h_n$, $\tau_n$, $\Xi(\tau,s)$ and $n_\xi (\tau,s)$ are given by (\ref{align:Hn}) to (\ref{align:nxi(tau,s)}). Then, for any infinite DoS sequence $\xi$ satisfying Assumptions \ref{assum:not_edge} to \ref{assum:bounded_time-varying_f}, we have
    $$\lim_{t\rightarrow +\infty} \hat{B}_d (t) = \inf \mathcal{D}(\xi)$$
    and
    $$\lim_{t\rightarrow +\infty} \hat{B}_f (t) = \inf \mathcal{F}(\xi).$$
\end{theorem}
\begin{proof}
    See Appendix \ref{appendix:proof_of_DoS_estimation}. \hfill $\blacksquare$
\end{proof}
\begin{remark}
    When $\xi$ is an infinite DoS sequence, there would be a sufficient amount of attack data available for learning. In that case, Theorem \ref{theo:improved_estimation} gives a concrete design, namely (\ref{align:hatBd}) and (\ref{align:hatBf}), to achieve the desired sharp estimation of duration- and frequency-bounds, which is a key improvement compared with \cite{YSun_arxiv} under Assumptions \ref{assum:bounded_time-varying_d} and \ref{assum:bounded_time-varying_f}. More specifically, the design in \cite{YSun_arxiv} considers the worst-case attack behavior that is observed by a defender, and thus the estimated bounds are loose (namely, much larger than the sharp bounds $\inf \mathcal{D}(\xi)$ and $\inf \mathcal{F}(\xi)$) when the worst-case behavior is stronger than average. Learning based on such loose bounds in \cite{YSun_arxiv} might lead to unnecessarily high control effort as compared to (\ref{align:hatBd}) and (\ref{align:hatBf}).
    To illustrate this point, a comparison simulation example is provided in Section \ref{sec:Simulation}.
\end{remark}

\begin{remark}
    According to Theorem \ref{theo:improved_estimation}, $\hat{B}_d (t)$ and $\hat{B}_f (t)$, respectively, can be arbitrarily close to $\inf \mathcal{D}(\xi)$ and $\inf \mathcal{F}(\xi)$ when $t$ is sufficiently large. Hence, when applying (\ref{align:hatBd}) and (\ref{align:hatBf}) to time-invariant control systems, designers can choose a sufficiently large initial time $t_0$ in order to obtain suitable estimates at the beginning of operation. In this sense, collecting attack data before a system starts operating is beneficial.
    
    Notably, it is generally difficult to quantitatively describe the minimum amount of data (namely, the minimum value of $t_0$) for suitable estimates, because it depends on how fast $\hat{B}_d (t)$ and $\hat{B}_f (t)$ converge, which can be affected by the specific attack strategy. See \cite[Section II-C]{YSun_arxiv} for an illustrative example on this point.
\end{remark}

\begin{remark}
    Designs (\ref{align:hatBd}) and (\ref{align:hatBf}) require acquisition of information on $\lvert \Xi(0,t) \rvert$ and $n_\xi (0,t)$. In principle, we can know these two quantities precisely by continuously monitoring the network traffic. In practice, however, continuous network monitoring is considered costly, and a more practical approach is to monitor only at some discrete time instants \cite{TSUNODA20083299}. For example, if we periodically send a test signal to the network with a period $\hbar$, then the system is under attack whenever this test signal cannot be detected at $t = k \hbar$, $k \in \mathbb{N}$. In this way, $\lvert \Xi(0,t) \rvert$ and $n_\xi (0,t)$ can be well approximated when $\hbar$ is sufficiently small.

    In fact, for the acquisition of $\lvert \Xi(0,t) \rvert$ and $n_\xi (0,t)$, a discrete-time attack model can yield a practical formulation. However, this would lead to much heavier notations and may obscure our main design idea. Hence, this paper considers only a continuous-time model; similar results can be obtained for discrete-time cases using the same idea.
\end{remark}

\section{Application to Feedback Stabilization} \label{sec:stabilization}
In this section, we illustrate how to utilize the improved DoS estimation for controller design by considering a classical feedback stabilization problem.
\subsection{Formulation of Stabilization Problem}
Consider the following system:
\begin{align} \label{align:LTI}
    \dot{x} (t) = A x(t) + B u(t), \quad \forall \, t\geqslant 0.
\end{align}
Here, all functions of the time variable $t$ are assumed to be right-continuous; $x(t) \in \mathbb{R}^{n_x}$ is the system state; $A \in \mathbb{R}^{n_x\times n_x}$ and $B \in \mathbb{R}^{n_x\times n_u}$ are known constant matrices; $u(t) \in \mathbb{R}^{n_u}$ is an input signal subject to the DoS sequence $\xi$, and it has the following form:
\begin{align} \label{align:actual_input}
    u(t) = \left\{
    \begin{array}{ll}
        0, \quad \text{if $t_k \in \Xi(0,+\infty)$} \\
        K(t_k) x(t_k), \qquad \text{else}
    \end{array}
    \right., \;
    \forall \, t \in [t_k,t_{k+1}),
\end{align}
where $\Xi(\tau,s)$ is given by (\ref{align:Xi(tau,s)}). Moreover, $\{t_k\}_{k=0}^\infty$ represents the sequence of sampling instants, and $K(t_k)$ is the feedback gain over $[t_k, t_{k+1})$. They are to be determined later.
As formulated by the first line of (\ref{align:actual_input}), the DoS sequence $\xi$ has a negative impact on the system: An attack at $t_k$ leads to transmission failure of $u(t)$ and, consequently, a zero input for all $t \in [t_k, t_{k+1})$.

The control objective is to design $\{t_k\}_{k=0}^\infty$ and $\{K(t_k)\}_{k=0}^\infty$ in (\ref{align:actual_input}), such that system (\ref{align:LTI}) achieves exponential stabilization with a desired decay rate $\zeta>0$. In other words, we want to ensure
\begin{align} \label{align:exponential_convergence}
        \| x(t) \| \leqslant C \|x_0\| e^{-\zeta t}, \quad \forall \, t \geqslant 0
    \end{align}
for some constant $C>0$ and any initial value $x(0) = x_0$.

The following assumption is necessary for designing the gain sequence $\{K(t_k)\}_{k=0}^\infty$.

\begin{assumption} \label{assum:stabilizable}
    For $A$ and $B$ in (\ref{align:LTI}), there exists a set of $n_u \times n_x$ matrices, denoted by $\{K_i \}_{i=1}^{M}$, such that $B K_i \neq 0$ and
    \begin{align} \label{align:Ki}
    P_i(A+B K_i) + (A+B K_i)^{\trans} P_i \leqslant -2\alpha(K_i) P_i.
    \end{align}
    Here, $\{P_i \in \mathbb{R}^{n_x \times n_x}\}_{i = 1}^M$ is a set of positive-definite matrices, and $\{\alpha(K_i) > 0\}_{i = 1}^M$ is a set of known positive scalars.
    Without loss of generality, let us specify
    \begin{align} \label{align:ascending_alpha}
        \zeta < \alpha(K_1) < \alpha(K_2) < \cdots < \alpha(K_M).
    \end{align}
\end{assumption}

\begin{remark}
Assumption \ref{assum:stabilizable} provides $M$ different options of admissible feedback gains with different levels of defense capability against DoS attacks.
    More specifically, when choosing the $i$-th gain, $K_i$, the system has a closed-loop decay rate no less than $\alpha(K_i)$. This $\alpha(K_i)$ is a dominant factor in determining the range of attacks that $K_i$ can deal with: As we will see later in Section \ref{subsec:Observation}, a larger value of $\alpha(K_i)$ means that $K_i$ can tolerate a wider range of attacks, while $K_i$ can only cover very weak DoS attacks if $\alpha(K_i)$ is very close to $\zeta$. Under Assumption \ref{assum:stabilizable}, the system's resilience against DoS is determined by $\alpha(K_M)$; Meanwhile, we can also choose other $K_i$ with smaller $\alpha(K_i)$ when a weak attacker is actually encountered.
    This paper will not discuss how to find $K_i$'s given the values of $\alpha(K_i)$'s, as this is a classical \textit{regional pole assignment} problem that has been well-studied, see \cite{Wonham_Pole-Assignment_TAC1967,Haddad_Regional_Pole_Assign_TAC1992} and the references thereafter.
\end{remark}

Now, we are ready to formulate the design problem.
Under Assumption \ref{assum:stabilizable}, we need to determine the sampling sequence $\{t_k\}_{k=0}^\infty$ and choose the gains $\{K(t_k)\}_{k=0}^\infty$ from the set $\{K_i\}_{i=1}^M$ based on our improved DoS estimation, such that the state $x(t)$ of system (\ref{align:LTI}) satisfies (\ref{align:exponential_convergence}). To be more precise, we rewrite the problem above as follows.
\begin{problem} \label{prob:feedback_stabilization}
    Consider system (\ref{align:LTI}) with a controller (\ref{align:actual_input}). For all $k \in \mathbb{N}_0$, let
    \begin{align} \label{align:tk_abstract}
    \left\{
    \begin{array}{ll}
        t_0 = 0, \\
        t_{k+1} = t_k + \Delta_k \left(\hat{B}_d (t_k), \hat{B}_f (t_k)\right)
    \end{array}
    \right.
    \end{align}
    and
    \begin{align} \label{align:Kk_abstract}
        K(t_k) = \mathcal{K}_k \left(\hat{B}_d (t_k), \hat{B}_f (t_k)\right),
    \end{align}
    where $\Delta_k (\cdot,\cdot)$ and $\mathcal{K}_k (\cdot,\cdot)$ are functions of the DoS estimation, namely $\hat{B}_d (t)$ and $\hat{B}_f (t)$ given by (\ref{align:hatBd}) and (\ref{align:hatBf}).
    How to design these functions $\Delta_k (\cdot,\cdot)$ and $\mathcal{K}_k (\cdot,\cdot)$, such that the system state $x(t)$ satisfies (\ref{align:exponential_convergence}) in the presence of the DoS sequence $\xi$?
    \hfill $\square$
\end{problem}

\begin{remark}
    Control designs based on (\ref{align:tk_abstract}) and (\ref{align:Kk_abstract}) imply an \textit{adaptive learning} process of control parameters: At each $t_k$, the controller computes the next sampling instant, $t_{k+1}$, and the feedback gain, $K(t_k)$, according to the real-time estimation $\hat{B}_d (t_k)$ and $\hat{B}_f (t_k)$. This is the main difference between this paper and the existing framework \cite{Persis_DoS_tac2015}, where both the gain and the sampling sequence are fixed in advance. Learning from $\hat{B}_d (t)$ and $\hat{B}_f (t)$ enables the system to choose appropriate control parameters according to real-time attack behaviors, even when attack information is unknown at the initial stage.
    Consequently, the resilience against DoS attacks can be maintained without always choosing the highest gain, $K_M$, unless a strong attacker is actually encountered.
\end{remark}


\subsection{An Important Observation for Gain Design} \label{subsec:Observation}
In order to choose an appropriate gain from the set $\{K_i\}_{i=1}^M$ in Assumption \ref{assum:stabilizable}, we first need to investigate the relationship between each gain choice and the range of DoS attacks that the resulting system can deal with. To be more specific, let us consider
\begin{align} \label{align:constantK}
        K(t_k) \equiv K_i
\end{align}
for an arbitrary $K_i$ chosen from $\{K_1,\cdots,K_M\}$. Consequently, the closed-loop decay rate is fixed to be $\alpha(K_i)$. This $\alpha(K_i)$, as shown in the following, is a dominant factor in determining the range of attacks that can be defended against by the system.
\begin{proposition} \label{prop:observation}
    Under Assumption \ref{assum:stabilizable}, consider system (\ref{align:LTI}) with feedback input (\ref{align:actual_input}), and let $K(t_k)$ be given by (\ref{align:constantK}).
    Then, there exists a design of the sampling sequence $\{t_k\}_{k=0}^\infty$ in (\ref{align:tk_abstract}) (which is dependent on $K_i$), such that for any DoS sequence $\xi$ satisfying Assumptions \ref{assum:not_edge} to \ref{assum:bounded_time-varying_f} and
    \begin{align} \label{align:range_of_xi}
        \inf \mathcal{D}(\xi) < \tilde{B}_d(K_i) \coloneqq \frac{(1-q) \alpha(K_i) - \zeta}{(1-q) \alpha(K_i) + \beta},
    \end{align}
    system (\ref{align:LTI}) achieves exponential stabilization with the desired decay rate $\zeta$. Here, $q \in (0,1)$ is a constant that can be flexibly chosen by designers such that $(1-q) \alpha(K_1) > \zeta$, and $\alpha(K_i)$ is given by Assumption \ref{assum:stabilizable}. In addition, $\beta \geqslant 0$ is an upper bound on the divergence rate of system (\ref{align:LTI}) during the open-loop operation induced by DoS attacks. More specifically, $\beta$ satisfies
    \begin{align} \label{align:beta}
        P_i A + A^{\trans} P_i \leqslant 2\beta P_i,\; \forall \, i = 1,\cdots,M,
    \end{align}
    where $P_i$ is given by Assumption \ref{assum:stabilizable}.
\end{proposition}
\begin{proof}
    See Appendix \ref{appendix:proof_of_prop2}. \hfill $\blacksquare$
\end{proof}
\begin{remark} \label{remark:trade-off}
Proposition \ref{prop:observation} reveals an important observation about the range of DoS attacks that each gain choice can dominate.
More precisely, for each fixed gain $K_i$, 
the control objective can be achieved as long as $\inf \mathcal{D}(\xi)$ is upper bounded by $\tilde{B}_d (K_i)$, according to (\ref{align:range_of_xi}).
Therefore, in order to cover as many DoS cases as possible using a constant gain, we should choose $K_M$ in (\ref{align:constantK}) to maximize the closed-loop decay rate $\alpha(K_i)$ (because $\tilde{B}_d (K_i)$ increases in $\alpha(K_i)$). This $K_M$, as compared to all other choices in $\{K_i\}_{i=1}^M$, is the highest gain that places the closed-loop poles farthest away from the imaginary axis, and thus maximizes the control effort. 
To avoid always choosing such a high gain and save resources, it is desirable to let $K(t_k)$ be adaptive to the DoS estimation, $\hat{B}_d (t_k)$ and $\hat{B}_f (t_k)$, such that a low gain can be finally chosen when actual attacks are weak. This is the motivation for our new design which will be presented in the next subsection.
\end{remark}

\subsection{Control Design Based on Improved DoS Estimation} \label{subsection:learning_gain}
Inspired by the discussion in Remark \ref{remark:trade-off}, we develop a new design in this subsection, enabling the controller to learn appropriate parameters from the DoS estimation $\hat{B}_d (t)$ and $\hat{B}_f (t)$. This design can deal with any DoS sequence $\xi$ satisfying $\inf \mathcal{D}(\xi) < \tilde{B}_d(K_M)$ (which is the maximum range of $\xi$ that can be covered by Proposition \ref{prop:observation} in Section \ref{subsec:Observation}) without always choosing the highest gain, $K_M$. In particular, if the value of $\inf \mathcal{D}(\xi)$ is small (which means that the actual attack is weak), then a mild gain---namely a $K_i$ with a small closed-loop decay rate $\alpha(K_i)$---will finally be chosen.

Let us formulate the design following the framework (\ref{align:tk_abstract}) and (\ref{align:Kk_abstract}).
To determine which gain to choose when $t = t_k$, let the function $\mathcal{K}_k(\cdot,\cdot)$ in (\ref{align:Kk_abstract}) be designed as follows:
\begin{align} \label{align:Kk_varyingK}
    \mathcal{K}_k \left(\hat{B}_d (t_k), \hat{B}_f (t_k)\right) = K_{i_k}.
\end{align}
Here, $i_k$ is an index number chosen from $i_k \in \{1, \cdots, M\}$, and it is a function of $\hat{B}_d (t_k)$. How to determine this $i_k$ involves some intermediate steps, and is put into (\ref{align:tildei_k}) and (\ref{align:i_k}) in Appendix \ref{appendix:ik} for continuity.
In addition, to determine the next sampling time, $t_{k+1}$, we design the function $\Delta_k (\cdot,\cdot)$ in (\ref{align:tk_abstract}) as
\begin{align} \label{align:Deltak_Kk}
    &\quad \Delta_k \left(\hat{B}_d (t_k), \hat{B}_f (t_k)\right) \nonumber\\
    &= \left\{
    \begin{array}{ll}
        \frac{1}{\hat{B}_f (t_k) + \delta}\left( \tilde{B}_d(K_{i_k}) - \hat{B}_d (t_k) \right), \\
        \qquad \text{if } t_k 
        \text{ is attacked and } \hat{B}_d (t_k) < \tilde{B}_d(K_{M}), \\
        \varrho_{i_k}, \quad \text{else},
    \end{array}
    \right.
\end{align}
where $\delta>0$ is a constant that can be arbitrarily chosen by designers. Notably, choosing a large $\delta$ can lead to small inter-sampling times $t_{k+1} - t_k$, according to the first line of (\ref{align:Deltak_Kk}); 
$\hat{B}_d (t)$ and $\hat{B}_f (t)$ are given by (\ref{align:hatBd}) and (\ref{align:hatBf}), respectively, and $\tilde{B}_d(K_i)$ is given by (\ref{align:range_of_xi}). In addition, for any $i\in \{1, \cdots, M\}$, $\varrho_i$ in (\ref{align:Deltak_Kk}) is defined as follows:
    \begin{align} \label{align:varrho_i}
        \varrho_i \coloneqq 
        \left\{
            \begin{array}{ll}
                \frac{1}{\mu_A} \ln \left( \frac{\sigma_i}{1+\sigma_i}\frac{\mu_A}{\| A+BK_i \|} + 1 \right), & \text{if }\mu_A>0, \\
                \frac{\sigma_i}{(1+\sigma_i)\|A+BK_i\|}, & \text{if } \mu_A \leqslant 0,
            \end{array}
        \right.
    \end{align}
where
$\sigma_i \coloneqq
            q \frac{\lambda_{\min}(P_i)}{\|P_i B K_i\|} \alpha(K_i) > 0$,
and $\mu_A$ is the logarithmic norm of $A$ (see \cite{TStrom_log-norm_SIAM1975}).

The design (\ref{align:Kk_varyingK}) and (\ref{align:Deltak_Kk}) can be illustrated by Algorithm \ref{algorithm:varying_gain}.

\begin{algorithm} \label{algorithm:varying_gain}
\small
    \KwInput{$k$, $\hat{B}_d(t_k)$ and $\hat{B}_f (t_k)$}\;
    \KwOutput{$K(t_k)$ and $t_{k+1}$}\;
    \If(\tcp*[f]{Initialization}){$k = 0$}{
      \KwInit{$\tilde{i}_k \leftarrow 1$, $i_k \leftarrow 1$}\;
      $K(t_k) \leftarrow K_1$, $t_{k+1} \leftarrow t_k + \varrho_1$\;
      \tcp*[f]{Output $K(t_0)$ and $t_{1}$}\\
      }
    \Else{
    \KwCalculate{$\tilde{i}_k$}, \KwLoad{$i_{k-1}$}\;
    \tcp*[f]{$\tilde{i}_k$ is calculated based on $\hat{B}_d (t_k)$}\\
    \tcp*[f]{See (\ref{align:tildei_k}) and Fig. \ref{fig:tilde_ik} for details}\\
    \eIf
    {$\tilde{i}_{k} = i_{k-1} - 1$}{$i_k \leftarrow i_{k-1}$\;}{
      $i_k \leftarrow \tilde{i}_k$\;
      }
    $K(t_k) \leftarrow K_{i_k}$\;
    \tcp*[f]{Output $K(t_k)$}\\
      \eIf
      {$t_k$ \emph{is attacked} \&\& $\hat{B}_d (t_k) < \tilde{B}_d(K_{M})$}{
      $\Delta_k \leftarrow \frac{1}{\hat{B}_f (t_k) + \delta}\left( \tilde{B}_d(K_{i_k}) - \hat{B}_d (t_k) \right)$\;
      }{
      $\Delta_k \leftarrow \varrho_{i_k}$\;
      }
    $t_{k+1} \leftarrow t_k + \Delta_k$\;
    }
    \tcp*[f]{Output $t_{k+1}$}\\
    \KwSave{$i_k$}.
    \caption{When $t = t_k$, how to determine the next sampling time $t_{k+1}$ and the gain $K(t_k)$ based on DoS data}
\end{algorithm}

We have the following result.
\begin{theorem} \label{theorem:ik_varyingK}
    Let the functions $\Delta_k(\cdot,\cdot)$ and $\mathcal{K}_k(\cdot,\cdot)$ be given by (\ref{align:Deltak_Kk}) and (\ref{align:Kk_varyingK}), respectively. Then, for any $\xi$ satisfying
    \begin{align} \label{align:range_of_xi_Kk}
        \inf\mathcal{D}(\xi) < \tilde{B}_d(K_M),
    \end{align}
    the following statements are true under Assumptions \ref{assum:not_edge} to \ref{assum:bounded_time-varying_f}.
    \begin{enumerate}
        \item There exists a constant $\underline{\Delta} > 0$ such that
        \begin{align} \label{align:Kk_underlineDelta}
            \Delta_k \coloneqq \Delta_k \left(\hat{B}_d (t_k), \hat{B}_f (t_k)\right) \geqslant \underline{\Delta},\quad \forall \, k \in \mathbb{N}_0.
        \end{align}
        \item There exists a finite integer $k_0 \geqslant 1$ such that
            $K_{i_k} = K_{i_{k_0}},\, \forall \, k\geqslant k_0$,
        and
        $\inf \mathcal{D}(\xi) < \tilde{B}_d(K_{i_{k_0}})$.
        \item For the $k_0$ given in 2), at least one of the following holds:
        \begin{itemize}
            \item[a)] There exists a finite constant $T_0 \geqslant t_{k_0}$, such that $t_k \notin \Xi(0,+\infty),\; \forall \, t_k \geqslant T_0$;
            \item[b)] There exist two finite constants, $\Bar{\Delta} > 0$ and $T_1 \geqslant t_{k_0}$, such that
        \begin{align} \label{align:barDelta-I-Kk}
            \inf \mathcal{D}(\xi) + \epsilon_2 + \Bar{\Delta} (\inf \mathcal{F}(\xi) + \epsilon_2) = \tilde{B}_d(K_{i_{k_0}})
        \end{align}
        and
        \begin{align} \label{align:barDelta-II-Kk}
            \Delta_k \leqslant \Bar{\Delta},\; \forall \, t_k \in \Xi (T_1,+\infty).
        \end{align}
        Here, $\epsilon_2 \coloneqq \frac{\underline{\Delta}}{4(1+\underline{\Delta})}\delta  > 0$ with $\underline{\Delta}$ given in the above 1).
        \end{itemize}
    \end{enumerate}
\end{theorem}
\begin{proof}
    See Appendix \ref{appendix:proof_Theo_ik} \hfill $\blacksquare$
\end{proof}

With the design (\ref{align:Kk_varyingK}) and (\ref{align:Deltak_Kk}), the desired exponential stabilization can be achieved, as shown by the following theorem.

\begin{theorem} \label{theorem:Kk}
    Under Assumptions \ref{assum:not_edge} to \ref{assum:stabilizable}, consider system (\ref{align:LTI}) with input (\ref{align:actual_input}). Let $\{t_k\}_{k=0}^\infty$ and $K(t_k)$ be determined based on (\ref{align:tk_abstract}) and (\ref{align:Kk_abstract}), where $\Delta_k (\cdot,\cdot)$ and $\mathcal{K}_k (\cdot,\cdot)$ are given by (\ref{align:Deltak_Kk}) and (\ref{align:Kk_varyingK}), respectively. Then, for any $\xi$ satisfying (\ref{align:range_of_xi_Kk}),
    system (\ref{align:LTI}) achieves exponential stabilization with the desired decay rate $\zeta$.
\end{theorem}
\begin{proof}
    See Appendix \ref{appendix:proof_Theo3}. \hfill $\blacksquare$
\end{proof}
\begin{remark}
    Theorems \ref{theorem:ik_varyingK} and \ref{theorem:Kk} show the effectiveness of our designs (\ref{align:Kk_varyingK}) and (\ref{align:Deltak_Kk}). More precisely, according to 1) and 3) in Theorem \ref{theorem:ik_varyingK}, a satisfactory sampling sequence can finally be obtained for control: 1) means that the inter-sampling time has a positive lower bound, which excludes the Zeno behavior; Moreover, 3) means that at least one of the following is true:
    \begin{itemize}
        \item[a)] No transmission after $T_0$ will be attacked, or
        \item[b)] Whenever a sampling instant after $T_1$ is attacked, the system's reaction is fast enough (namely, the next sampling interval is no greater than $\Bar{\Delta}$ time units) to offset the sampling failure.
    \end{itemize}
    Either a) or b) above ensures sufficiently many successful transmissions after a certain period of time.
    As for 2) in Theorem \ref{theorem:ik_varyingK}, it means that the gain choice will finally converge to some $K_{i_{k_0}}$ which satisfies $\inf \mathcal{D}(\xi) < \tilde{B}_d(K_{i_{k_0}})$. This is exactly the condition (\ref{align:range_of_xi}) in Proposition \ref{prop:observation}. Therefore, this final gain choice $K_{i_{k_0}}$ is able to dominate the DoS sequence $\xi$ and achieve our control objective (which is proved by Theorem \ref{theorem:Kk}).
\end{remark}

\section{Numerical Simulations} \label{sec:Simulation}
\begin{figure}[ht]
    \centering
    \includegraphics[width=0.6\linewidth]{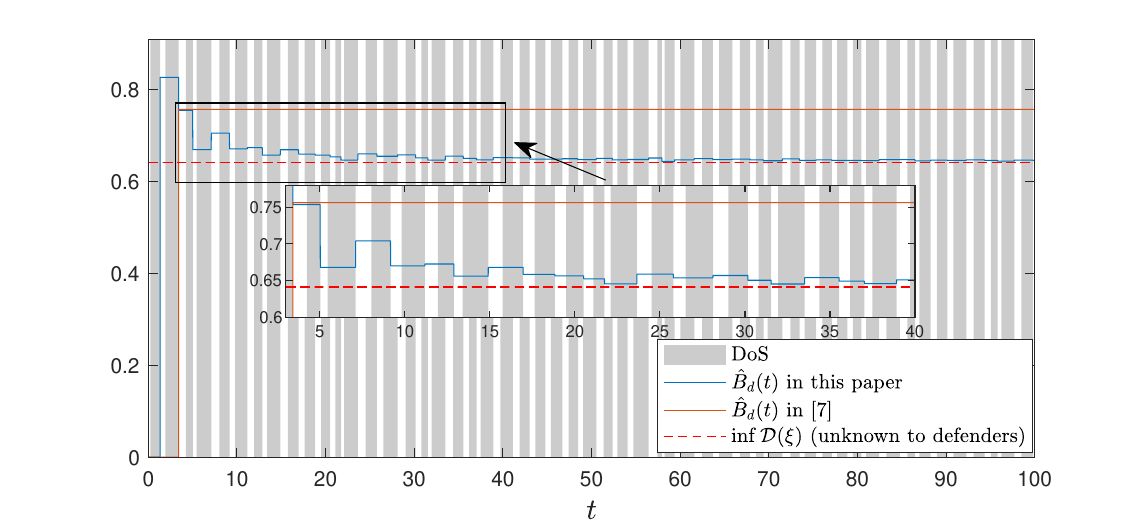}
    \includegraphics[width=0.6\linewidth]{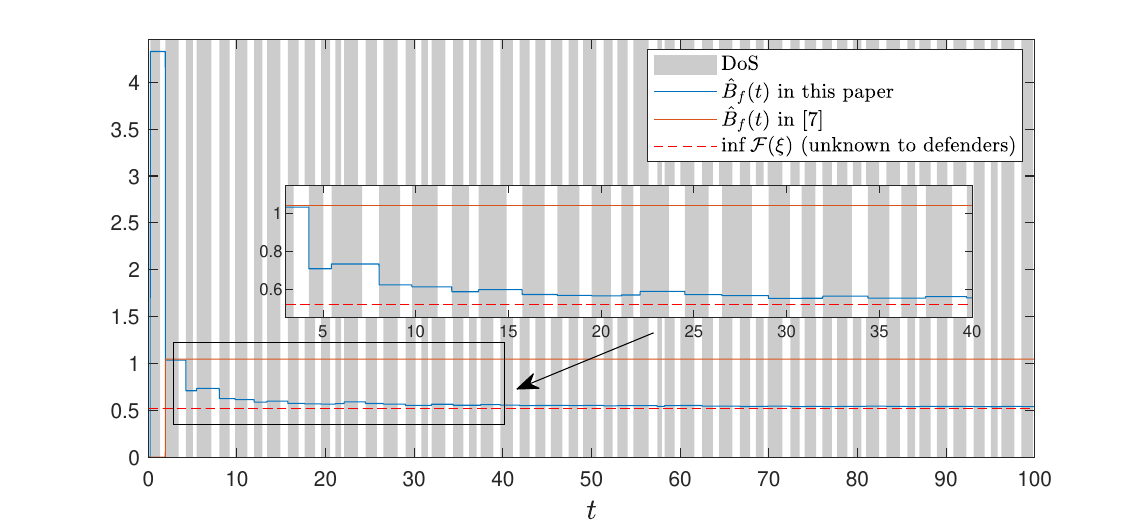}
    \caption{Comparisons between the DoS estimation in this paper and in \cite{YSun_arxiv}.}
    \label{fig:compare_estimation}
\end{figure}

In this section, we present simulation results to illustrate the advantage of designing controllers based on our improved DoS estimation.
First, we compare the new DoS estimation (\ref{align:hatBd}) and (\ref{align:hatBf}) in this paper with the previous design in \cite{YSun_arxiv}, that is,
    \begin{align} \label{align:old_hatBd}
        \hat{B}_d (t) \coloneqq 
        \left\{
        \begin{array}{lcl}
            \epsilon_0,\qquad t \in [0,h_\ell+\tau_\ell), \\
            \max_{\ell\leqslant j \leqslant n} \left\{ \epsilon_0,\theta \frac{\lvert \Xi(0,h_j + \tau_j) \rvert}{h_j + \tau_j} + (1-\theta) \right\},\\
            \qquad \qquad \qquad t \in [h_n + \tau_n, h_{n+1} + \tau_{n+1})
        \end{array}
        \right.
    \end{align}
    and
    \begin{align} \label{align:old_hatBf}
        \hat{B}_f (t) \coloneqq
        \left\{
        \begin{array}{ll}
            \epsilon_0, & t \in [0,h_\ell), \\
            \max_{\ell \leqslant j \leqslant n} \left\{\epsilon_0, \frac{n_\xi (0,h_j)}{{\theta}h_j} \right\}, & t \in [h_n, h_{n+1})
        \end{array}
        \right.
    \end{align}
    where $\ell \geqslant 2$ and $\theta \in (0,1)$ can be flexibly chosen. For comparison, we fix $\ell = 2$ and $\theta = 0.99$.
Let us consider a randomly generated DoS sequence $\xi$ (see Fig. \ref{fig:compare_estimation}, in which the vertical gray stripes represent time intervals over which the system is under attacks). As shown by Fig. \ref{fig:compare_estimation}, the improved DoS estimation converges to the desired sharp bounds at $t \rightarrow +\infty$, while the previous one in \cite{YSun_arxiv} merely provides loose upper bounds of the duration and frequency parameters.

\begin{figure}[ht]
    \centering

    \subfigure[Actual exponential convergence rate of system (\ref{align:simulation_LTI}).]{
    \includegraphics[width=0.6\linewidth]{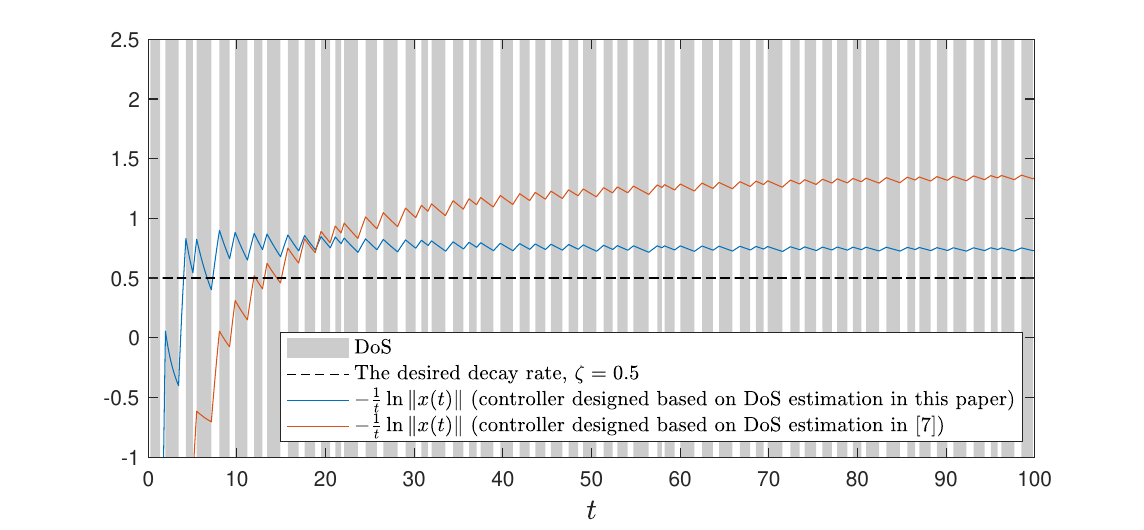}
    \label{subfig:a}
    }
    \subfigure[Closed-loop decay rate corresponding to gain choices over time.]{
    \includegraphics[width=0.6\linewidth]{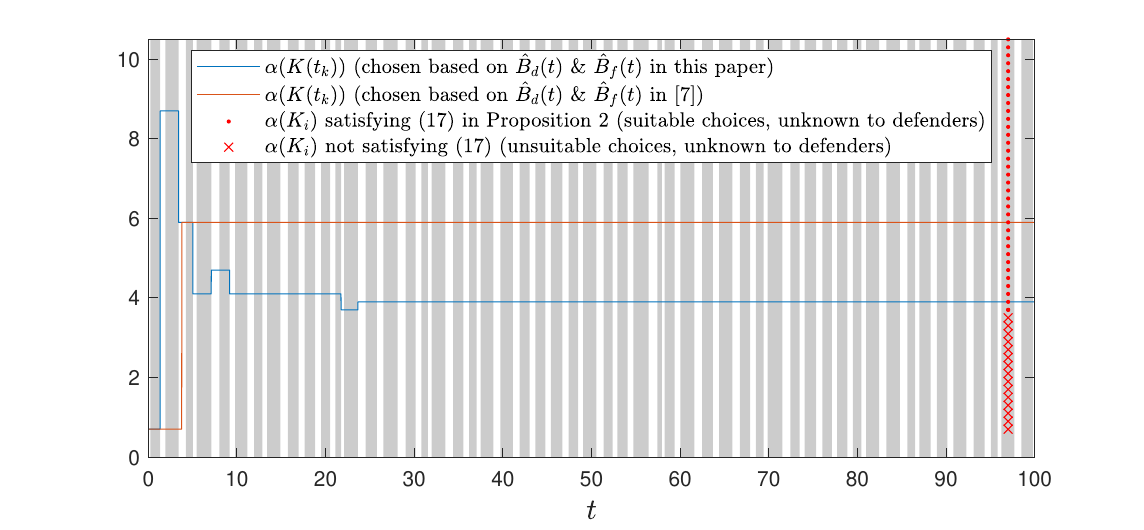}
    \label{subfig:b}
    }
    \subfigure[Inter-sampling times $t_{k+1} - t_k$.]{
    \includegraphics[width=0.6\linewidth]{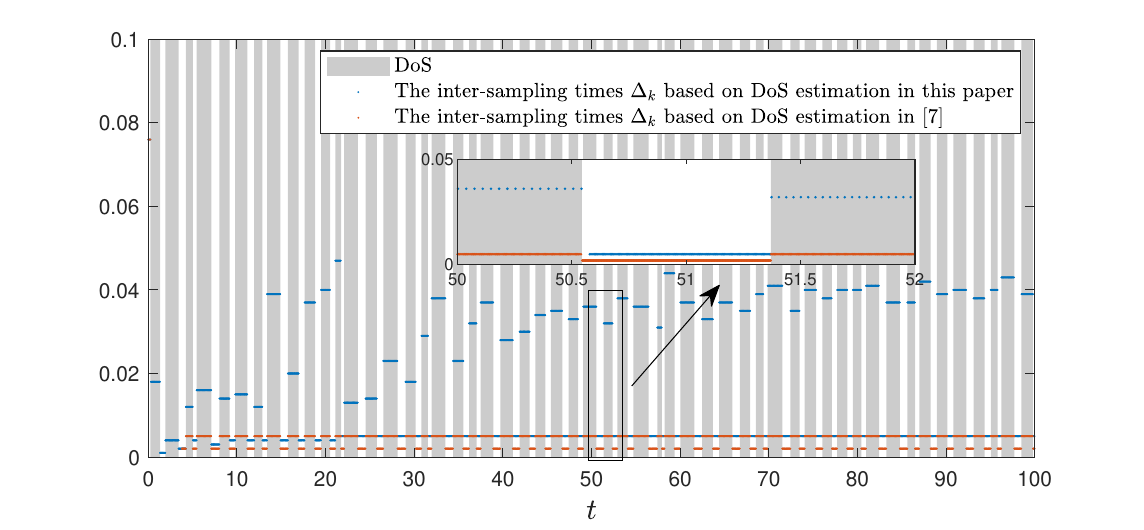}
    \label{subfig:c}
    }
    \subfigure[Control input $u(t)$.]{
    \includegraphics[width=0.6\linewidth]{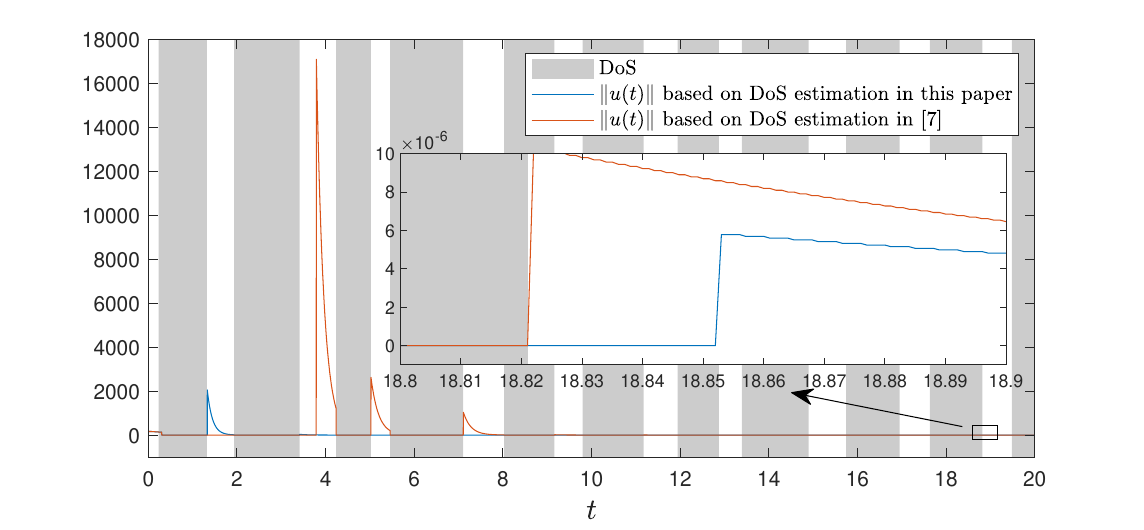}
    \label{subfig:d}
    }
    \caption{Comparisons of control performances based on different DoS estimation.}
    \label{fig:performance_comparison}
\end{figure}

Next, we compare the performance of our control design in Section \ref{sec:stabilization} based on the two different DoS estimations in Fig. \ref{fig:compare_estimation}.
Notably, although our design is applicable to systems of any finite dimension, here we consider the following scalar system
\begin{align} \label{align:simulation_LTI}
    \dot{x}(t) = x(t) + u(t)
\end{align}
for clearer illustration (because the control effort corresponding to each gain choice can be clearly reflected by the position of the single closed-loop pole).
Let the desired exponential decay rate in Problem \ref{prob:feedback_stabilization} be $\zeta = 0.5$, and let all gain choices in Assumption \ref{assum:stabilizable} be
$K_i = - 0.2 i - 1.5,\; i = 1, 2, \cdots, 50$.
Then, we have 
$$\alpha(K_i) = 0.2i + 0.5,\; i = 1, 2, \cdots, 50.$$
Under the DoS attacks in Fig. \ref{fig:compare_estimation}, we first apply the control design in Theorem \ref{theorem:Kk} (with $\delta$ in (\ref{align:Deltak_Kk}) chosen to be $0.01$), and then replace $\hat{B}_d (t)$ and $\hat{B}_f (t)$ in the design with (\ref{align:old_hatBd}) and (\ref{align:old_hatBf}), respectively. Fig. \ref{subfig:a} shows the actual decay rate of the system (namely, $-\frac{1}{t} \ln \|x(t)\|$) based on two different DoS estimations. As we can see, both designs can achieve the desired decay rate, and the system designed in \cite{YSun_arxiv} converges even faster. The cost of such faster convergence, as shown by Figs. \ref{subfig:b} and \ref{subfig:c}, respectively, is to choose a gain much higher than necessary and to sample at an excessively high rate. More specifically, $K_{27}$ with $\alpha(K_{27}) = 5.9$ is chosen, and the inter-sampling times $t_{k+1} - t_k < 0.01$.
In contrast, the design in Theorem \ref{theorem:Kk} finally chooses the second-lowest gain, namely $K_{17}$ with $\alpha(K_{17}) = 3.9$, among all choices satisfying (\ref{align:range_of_xi}); The inter-sampling times determined by Theorem \ref{theorem:Kk} are also relatively larger.
We can also see in Fig. \ref{subfig:d} the difference of input signals: $\| u(t) \|$ is much larger if the controller is designed in \cite{YSun_arxiv}. In particular, when designed in \cite{YSun_arxiv}, the peak value of $\| u(t) \|$ is over $1.7 \times 10^4$, which might not be suitable for systems with input constraints.
In summary, Fig. \ref{fig:performance_comparison} 
clearly shows the advantage of our improved DoS estimation in reducing control effort.

In fact, according to our simulation experiments on $200$ random DoS sequences $\xi$, the gain chosen based on the previous DoS estimation (\ref{align:old_hatBd}) and (\ref{align:old_hatBf}) can be excessively high. For the worst-case scenario, there are more than $20$ gains satisfying (\ref{align:range_of_xi}) lower than the gain chosen based on (\ref{align:old_hatBd}) and (\ref{align:old_hatBf}). By contrast, the control design in Theorem \ref{theorem:Kk} always chooses one of the lowest three gains that satisfy (\ref{align:range_of_xi}). It is of interest to investigate how to ensure that the optimal gain is finally chosen. This, however, requires a reconsideration of the design of $i_k$ in Appendix \ref{appendix:ik}, and is left as an important future direction.

\section{Conclusion}
In this paper, we have improved the DoS estimation technique in \cite{YSun_arxiv} to obtain sharp duration- and frequency-bounds of DoS attacks, enabling systems to adaptively learn control parameters from real-time DoS data. Based on the improved DoS estimation, a concrete design scheme has been presented to address a feedback stabilization problem. Simulation results has been provided to illustrate the significant reduction in control effort as compared to \cite{YSun_arxiv}.

Future directions include how to relax Assumptions \ref{assum:bounded_time-varying_d} and \ref{assum:bounded_time-varying_f} from a stochastic process perspective (e.g., using the method proposed by \cite{Ishii_DoS_random_tac2017}), and how to ensure the optimal gain choice. It is also of interest to apply the method in this paper to more control designs, such as PID control or $H_\infty$ control problems. Moreover, the improved DoS estimation would help develop new theories to address control problems with state or input constraints.

\section{Appendix} \label{sec:appendix}

\subsection{Proof of Theorem \ref{theo:improved_estimation}} \label{appendix:proof_of_DoS_estimation}

The following result can facilitate the proof.
\begin{lemma} \label{lemma:limit}
    For any infinite DoS sequence $\xi$ satisfying Assumptions \ref{assum:not_edge}, \ref{assum:bounded_time-varying_d} and \ref{assum:bounded_time-varying_f}, there holds
        $$\lim_{n \rightarrow \infty} \frac{\lvert \Xi(0,h_n+\tau_n)\rvert}{h_n+\tau_n} = \lim_{t\rightarrow +\infty} \frac{\lvert \Xi(0,t) \rvert}{t} = \inf \mathcal{D}(\xi)$$
    and
        $$\lim_{n \rightarrow \infty} \frac{n_\xi (0,h_n)}{h_n} = \lim_{t\rightarrow +\infty} \frac{n_\xi (0,t) }{t} = \inf \mathcal{F}(\xi).$$
\end{lemma}
\begin{proof}
    We only prove the first equality, and the second one holds following a similar reasoning.
    According to \cite[Lemmas 1 and 2]{YSun_arxiv}, it suffices to show that
    \begin{align} \label{align:sup=inf}
    \liminf_{t\rightarrow+\infty} \frac{\lvert \Xi(0,t) \rvert}{t} = \limsup_{t\rightarrow+\infty} \frac{\lvert \Xi(0,t) \rvert}{t}.
    \end{align}
    If (\ref{align:sup=inf}) is false, then we can find real numbers $\varepsilon_0 > 0$ and $\tau_c>\tau_b>\tau_a > 0$ such that
    \begin{enumerate}
        \item $\frac{\lvert\Xi(0,\tau_a)\rvert}{\tau_a} < \frac{\lvert\Xi(0,\tau_b)\rvert}{\tau_b} - \varepsilon_0$ and $\frac{\lvert\Xi(0,\tau_c)\rvert}{\tau_c} < \frac{\lvert\Xi(0,\tau_b)\rvert}{\tau_b} - \varepsilon_0$.
        \item $h \coloneqq \tau_b - \tau_a$ is sufficiently large, such that $\frac{\phi_d(h)}{h} < \frac{\varepsilon_0}{2}$ (the existence of such an $h$ is due to Assumption \ref{assum:bounded_time-varying_d}).
        \item $\tau_c - \tau_b \geqslant mh$, where $m \in \mathbb{N}_+$ and $m > \frac{2}{\varepsilon_0}$.
    \end{enumerate}

    According to the above 1) and 2), we have
    \begin{align} \label{align:ratio_increase}
        \frac{\lvert \Xi (\tau_a, \tau_b) \rvert}{\tau_b - \tau_a} = \frac{\lvert \Xi (\tau_a, \tau_a + h) \rvert}{h} > \frac{\lvert\Xi(0,\tau_b)\rvert}{\tau_b}
    \end{align}
    and
    \begin{align} \label{align:ratio_decrease}
        \frac{\lvert \Xi (\tau_b, \tau_c) \rvert}{\tau_c - \tau_b} < \frac{\lvert\Xi(0,\tau_b)\rvert}{\tau_b} - \varepsilon_0.
    \end{align}

    Let us denote by $\tilde{m} \coloneqq \left\lfloor \frac{\tau_c - \tau_b}{h} \right\rfloor$. By the above 3), there holds $\tilde{m} \geqslant m > \frac{2}{\varepsilon_0}$. Furthermore, (\ref{align:ratio_decrease}) implies that
    \begin{align*}
        &\quad \sum_{i=1}^{\tilde{m}} \lvert \Xi(\tau_b + (i-1)h, \tau_b + ih) \rvert = \lvert \Xi(\tau_b, \tau_b + \tilde{m}h) \rvert \\
        &\leqslant \lvert \Xi(\tau_b, \tau_c) \rvert < (\tau_c - \tau_b) \left( \frac{\lvert\Xi(0,\tau_b)\rvert}{\tau_b} - \varepsilon_0 \right) \\
        &\leqslant (\tilde{m}+1) h \left( \frac{\lvert\Xi(0,\tau_b)\rvert}{\tau_b} - \varepsilon_0 \right).
    \end{align*}
    Hence, there exists an $i_0 \in \{1,2,\cdots,\tilde{m}\}$ such that
    \begin{align*}
        \lvert \Xi(\tau_b + (i_0-1)h, \tau_b + i_0 h) \rvert &< \frac{\tilde{m}+1}{\tilde{m}} h \left( \frac{\lvert\Xi(0,\tau_b)\rvert}{\tau_b} - \varepsilon_0 \right) \\
        &\leqslant \left(\frac{\lvert\Xi(0,\tau_b)\rvert}{\tau_b} - \varepsilon_0\right) h + \frac{1}{\tilde{m}}h \\
        &< \left(\frac{\lvert\Xi(0,\tau_b)\rvert}{\tau_b} - \frac{\varepsilon_0}{2}\right) h.
    \end{align*}
    Here, the last inequality follows from the choice of $m$ in the above 3).
    Then, if we denote $t_a \coloneqq \tau_a$ and $t_b \coloneqq \tau_b + (i_0-1)h$, it follows from (\ref{align:ratio_increase}) that
    $$\Big\lvert 
        \lvert \Xi(t_a, t_a+h) \rvert - \lvert \Xi(t_b, t_b+h) \rvert
        \Big\rvert > \frac{\varepsilon_0}{2}h > \phi_d(h),$$
    where the last inequality holds due to the choice of $h$ in the above 2). This contradicts Assumption \ref{assum:bounded_time-varying_d}. The proof of Lemma \ref{lemma:limit} is therefore completed.
    
    Clearly, Theorem \ref{theo:improved_estimation} directly follows from Lemma \ref{lemma:limit}. The proof is completed. \hfill $\blacksquare$
\end{proof}

\subsection{Proof of Proposition \ref{prop:observation}} \label{appendix:proof_of_prop2}
We prove the proposition by directly providing a concrete design of $\{t_k\}_{k=0}^\infty$ in a form of (\ref{align:tk_abstract}). Let the function $\Delta_k (\cdot, \cdot)$ in (\ref{align:tk_abstract}) be
\begin{align} \label{align:Delta_fixed_K}
    &\quad \Delta_k \left(\hat{B}_d (t_k), \hat{B}_f (t_k)\right) \nonumber\\
    &= \left\{
    \begin{array}{ll}
        \frac{1}{\hat{B}_f (t_k) + \delta}\left( \tilde{B}_d(K_i) - \hat{B}_d (t_k) \right), \\
        \qquad \text{if } t_k 
        \text{ is attacked and } \hat{B}_d (t_k) < \tilde{B}_d(K_i), \\
        \varrho_i, \text{ else},
    \end{array}
    \right.
\end{align}
where $\delta > 0$ is a parameter that can be arbitrarily chosen by designers, $\tilde{B}_d (K_i)$ is given by (\ref{align:range_of_xi}), $\hat{B}_d (t)$ and $\hat{B}_f (t)$ are given by (\ref{align:hatBd}) and (\ref{align:hatBf}), respectively, and $\varrho_i$ is given by (\ref{align:varrho_i}).

Our proof is based on the following two lemmas.

\begin{lemma} \label{lemma:D+V}
    Let all conditions in Proposition \ref{prop:observation} be satisfied, and let $\{t_k\}_{k = 0}^\infty$ be designed by (\ref{align:tk_abstract}) and (\ref{align:Delta_fixed_K}). Then, for $V_i (t) \coloneqq x^{\trans}(t) P_i x(t)$ and any $t_k \notin \Xi(0,+\infty)$, there holds
    \begin{align} \label{align:D+V_negative}
        D^+ V_i (t) \leqslant -2 (1-q) \alpha(K_i) V_i (t),\quad \forall \, t \in [t_k,t_{k+1}).
    \end{align}
    In addition, for $t_k \in \Xi(0,+\infty)$, there holds
    \begin{align} \label{align:D+V_positive}
        D^+ V_i (t) \leqslant 2\beta V_i (t),\; \forall\, t \in [t_k, t_{k+1}).
    \end{align}
    Here, all notations can be found in Proposition \ref{prop:observation}. \hfill $\square$
\end{lemma}
\begin{proof}
    For any $t_k \notin \Xi(0,+\infty)$, there holds $t_{k+1} = t_k + \varrho_i$ according to (\ref{align:Delta_fixed_K}), and $u(t) = K_i x(t_k)$ holds for all $t \in [t_k,t_{k+1})$, according to (\ref{align:actual_input}). Then, for $t_k \notin \Xi(0,+\infty)$, we have
    \begin{align*}
    D^+ V_i (t) &\leqslant -2 \alpha(K_i) V_i (t) + 2 \|P_i B K_i\| \|x(t)\| \|e(t)\|,\\ &\qquad \qquad \qquad \qquad \qquad \qquad \qquad \forall \, t \in [t_k,t_{k+1}).
    \end{align*}
    Thus, in order to prove (\ref{align:D+V_negative}), it suffices to show
    $$\|e(t)\| \leqslant \sigma_i \|x(t)\| \coloneqq q\frac{\lambda_{\min}(P_i)}{\|P_i B K_i\|}\alpha(K_i) \|x(t)\|,\, \forall \, t \in [t_k,t_{k+1})$$
    for $t_k \notin \Xi(0,+\infty)$.
    The proof of this inequality is quite similar to \cite[Lemma 1]{Persis_DoS_tac2015}, and is omitted here to avoid repetition.

    For any $t_k \in \Xi(0,+\infty)$, there holds $u(t) = 0$, and thus
    $$D^+ V_i (t) = x^{\trans} (t) (P_i A + A^{\trans} P_i) x(t) \leqslant 2\beta V_i (t),$$
    where the inequality follows from (\ref{align:beta}). This is exactly (\ref{align:D+V_positive}), and the proof of Lemma \ref{lemma:D+V} is completed. \hfill $\blacksquare$
\end{proof}

\begin{lemma} \label{lemma:barDelta}
    Let all conditions in Proposition \ref{prop:observation} be satisfied, and let $\{t_k\}_{k = 0}^\infty$ be designed by (\ref{align:tk_abstract}) and (\ref{align:Delta_fixed_K}). Then, the following statements are true when $\xi$ is an infinite DoS sequence.
    \begin{enumerate}
        \item There exists a constant $\underline{\Delta} > 0$ such that
        \begin{align} \label{align:underlineDelta}
        \Delta_k \coloneqq \Delta_k \left(\hat{B}_d (t_k), \hat{B}_f (t_k)\right) \geqslant \underline{\Delta}, \quad \forall \, k \in \mathbb{N}_0.
        \end{align}
        \item There exist two constants $\Bar{\Delta} > 0$ and $T_1 \geqslant 0$ that satisfy
        \begin{align} \label{align:barDelta-I}
            \inf \mathcal{D}(\xi) + \epsilon_2 + \Bar{\Delta} (\inf \mathcal{F}(\xi) + \epsilon_2) = \tilde{B}_d(K_i)
        \end{align}
        and
        \begin{align} \label{align:barDelta-II}
            \Delta_k \leqslant \Bar{\Delta},\; \forall \, t_k \in \Xi (T_1,+\infty).
        \end{align}
        Here, $\epsilon_2 \coloneqq \frac{\underline{\Delta}}{4(1+\underline{\Delta})}\delta  > 0$ and $\underline{\Delta}$ is given in the above statement 1). \hfill $\square$
    \end{enumerate}
\end{lemma}

\begin{proof}
    The proof of this lemma is a simple version of the proof in Appendix \ref{appendix:Theo_ik_infinite}, and some overlaps are omitted to avoid repetition. According to Theorem \ref{theo:improved_estimation}, Assumption \ref{assum:not_edge} and (\ref{align:range_of_xi}), we have
    \begin{align} \label{align:limitBd}
    \lim_{t \rightarrow +\infty} \hat{B}_d (t) = \inf \mathcal{D}(\xi) < \tilde{B}_d (K_i)
    \end{align}
    and
    \begin{align} \label{align:limitBf}
    \lim_{t \rightarrow +\infty} \hat{B}_f (t) = \inf \mathcal{F}(\xi) < +\infty.
    \end{align}
    Hence, $\Delta_k$ is always positive and does not converge to zero, so (\ref{align:underlineDelta}) is true, and thus $t_k \rightarrow +\infty$. In addition, in view of (\ref{align:range_of_xi}), (\ref{align:limitBd}) and (\ref{align:limitBf}), we can find a $T_1 \geqslant 0$ such that
    $$\inf \mathcal{D}(\xi) - \epsilon_2 < \hat{B}_d (t_k) < \tilde{B}_d (K_i)$$
    and
    $$\inf \mathcal{F}(\xi) - \epsilon_2 < \hat{B}_f (t_k)$$
    hold for any $t_k \geqslant T_1$. Then, (\ref{align:Delta_fixed_K}) implies the following inequality for all $t_k \in \Xi(T_1, +\infty)$:
    \begin{align*}
    \tilde{B}_d (K_i) &= \hat{B}_d (t_k) + \Delta_k \times \left( \hat{B}_f (t_k) + \delta \right) \nonumber\\
    &> \inf \mathcal{D}(\xi) - \epsilon_2 + \Delta_k \times \left( \inf \mathcal{F}(\xi) - \epsilon_2 + \delta \right).
    \end{align*}
    Combining this with (\ref{align:underlineDelta}), we can obtain
    $$\tilde{B}_d (K_i) > \inf \mathcal{D}(\xi) + \epsilon_2 + \Delta_k \times \left( \inf \mathcal{F}(\xi) + \epsilon_2 \right).$$
    Hence, the positive $\Bar{\Delta}$ satisfying (\ref{align:barDelta-I}) and (\ref{align:barDelta-II}) can be found.
    \hfill $\blacksquare$
\end{proof}

Now we proceed the proof of Proposition \ref{prop:observation}. There are two cases to be discussed:
\begin{itemize}
    \item[(1)] $\#\xi = N^\ast < +\infty$;
    \item[(2)] $\xi$ is an infinite DoS sequence.
\end{itemize}
For clarity, we consider these two cases separately.

\subsubsection{Proof for case (1)}
In this case, there are no more than $N^\ast + 2$ possible values of $\Delta_k \left(\hat{B}_d (t_k), \hat{B}_f (t_k)\right)$ in (\ref{align:Delta_fixed_K}), and all these values are positive and finite. Hence, $t_k \rightarrow +\infty$ as $k \rightarrow \infty$, and we can select a finite integer $k^\ast$ such that $t_{k^\ast} \in ( h_{N^\ast} + \tau_{N^\ast}, +\infty)$. Clearly, all sampling instants after this $t_{k^\ast}$ are free from DoS attacks. Then,
according to Lemma \ref{lemma:D+V}, there holds
$$D^+ V_i (t) \leqslant 2\beta V_i (t), \; \forall \, t \in [0,t_{k^\ast})$$
and
$$D^+ V_i (t) \leqslant -2(1-q)\alpha(K_i) V_i (t), \; \forall \, t \in [t_{k^\ast},+\infty).$$
Denoting $\tilde{\alpha}_i \coloneqq (1-q)\alpha(K_i)$ for notation simplicity, we obtain
$$V_i (t) \leqslant e^{2\beta t_{k^\ast}} V_i (0) e^{-2\tilde{\alpha}_i \left( t-t_{k^\ast} \right)}, \; \forall \, t\geqslant 0,$$
which further implies
\begin{align*}
    \|x(t)\| &\leqslant \sqrt{\frac{e^{2\left(\tilde{\alpha}_i + \beta\right) t_{k^\ast}} V_i (0)}{\lambda_{\min}(P_i)}} e^{-\tilde{\alpha}_i t}\\
    &< \sqrt{\frac{e^{2\left(\tilde{\alpha}_i + \beta\right) t_{k^\ast}} V_i (0)}{\lambda_{\min}(P_i)}} e^{-\zeta t}\\
    &\leqslant \sqrt{\frac{e^{2\left(\tilde{\alpha}_i + \beta\right) t_{k^\ast}} \lambda_{\max}(P_i)}{\lambda_{\min}(P_i)}} \|x(0)\| e^{-\zeta t}, \; \forall \, t\geqslant 0.
\end{align*}
Here, the second inequality follows from (\ref{align:range_of_xi}) and the fact that $\inf \mathcal{D}(\xi) \geqslant 0$.

\subsubsection{Proof for case (2)}
In this case, we use Lemma \ref{lemma:barDelta} to facilitate the proof. By (\ref{align:underlineDelta}), there holds $t_k \rightarrow +\infty$.
Let us denote
\begin{align} \label{align:tildeXi}
    \Tilde{\Xi}(\tau,s) \coloneqq [\tau,s] \cap \left( \bigcup_{t_k \in \Xi(0,+\infty)} [t_k, t_{k+1}) \right)
\end{align}
and
\begin{align} \label{align:tildeTheta}
    \Tilde{\Theta}(\tau,s) \coloneqq [\tau,s] \setminus \Tilde{\Xi}(\tau,s).
\end{align}
Then, we can conclude from Lemma \ref{lemma:D+V} that
\begin{align} \label{align:V<=exp}
    V_i (t) &\leqslant e^{-2\tilde{\alpha}_i \left\lvert \Tilde{\Theta}(0,t) \right \rvert + 2\beta \left\lvert \Tilde{\Xi}(0,t) \right \rvert} V_i (0),\; \forall \, t \geqslant 0,
\end{align}
where we recall $\tilde{\alpha}_i \coloneqq (1-q) \alpha(K_i)$.
In order to derive an upper bound for $V_i (t)$ based on (\ref{align:V<=exp}), let us consider the constant $T_1$ given by Lemma \ref{lemma:barDelta}, and select a finite integer $\tilde{k}$ such that $t_{\tilde{k}} \in (T_1,+\infty)$. Then, it is easy to conclude from (\ref{align:V<=exp}) that
\begin{align} \label{align:V<=exp_finite}
    V_i (t) &\leqslant e^{2\beta t_{\tilde{k}}} V_i (0),\; \forall \, t \in [0,t_{\tilde{k}}].
\end{align}
For $t \in (t_{\tilde{k}}, +\infty)$, we can estimate the term $\left\lvert \Tilde{\Xi}(0,t) \right \rvert$ as follows:
\begin{align} \label{align:|Xi~|_upper-bound}
            \left\lvert \Tilde{\Xi}(0,t) \right \rvert 
            &= \left \lvert \Tilde{\Xi}(0,t_{\tilde{k}}) \right \rvert + \left \lvert \Tilde{\Xi}(t_{\tilde{k}},t) \right \rvert \nonumber\\
            &\leqslant t_{\tilde{k}} + \left \lvert \Tilde{\Xi}(t_{\tilde{k}},t) \right \rvert \nonumber\\
            &= t_{\tilde{k}} + \left\lvert [t_{\tilde{k}},t] \cap \left( \bigcup_{t_k \in \Xi(0,+\infty)} [t_k, t_{k+1}) \right) \right\rvert \nonumber\\
            &= t_{\tilde{k}} + \left\lvert [t_{\tilde{k}},t] \cap \left( \bigcup_{\substack{t_k \in \Xi(0,+\infty) \\ [t_k, t_{k+1}) \subseteq \Xi(0,+\infty)}} [t_k, t_{k+1}) \right) \right\rvert \nonumber\\
            &\qquad + \left\lvert [t_{\tilde{k}},t] \cap \left( \bigcup_{\substack{t_k \in \Xi(0,+\infty) \\ [t_k, t_{k+1}) \nsubseteq \Xi(0,+\infty)}} [t_k, t_{k+1}) \right) \right\rvert \nonumber\\
            &\leqslant t_{\tilde{k}} + \lvert \Xi(t_{\tilde{k}},t) \rvert  \nonumber\\
            &\qquad + \left\lvert [t_{\tilde{k}},t] \cap \left( \bigcup_{\substack{t_k \in \Xi(0,+\infty) \\ [t_k, t_{k+1}) \nsubseteq \Xi(0,+\infty)}} [t_k, t_{k+1}) \right) \right\rvert \nonumber\\
            &\leqslant t_{\tilde{k}} + \lvert \Xi(t_{\tilde{k}},t) \rvert + \left(1 + n_\xi (t_{\tilde{k}},t)\right) \Bar{\Delta},\; \forall \, t > t_{\tilde{k}}.
        \end{align}
        Here, the second last inequality holds because 
        $$\left([t_{\tilde{k}},t] \cap \left( \bigcup_{\substack{t_k \in \Xi(0,+\infty) \\ [t_k, t_{k+1}) \subseteq \Xi(0,+\infty)}} [t_k, t_{k+1}) \right)\right) \subseteq \Xi(t_{\tilde{k}},t).$$
        As for the last line of (\ref{align:|Xi~|_upper-bound}), if $t_k \in \Xi(0,+\infty)$ but $[t_k, t_{k+1}) \nsubseteq \Xi(0,+\infty)$, there is at least one termination of DoS attacks, namely $h_n + \tau_n$, contained in $[t_k, t_{k+1})$. Consequently, the number of intervals $[t_k, t_{k+1})$ in the set
        $$[t_{\tilde{k}},t] \cap \left( \bigcup_{\substack{t_k \in \Xi(0,+\infty) \\ [t_k, t_{k+1}) \nsubseteq \Xi(0,+\infty)}} [t_k, t_{k+1}) \right) $$
        is no more than the number of DoS \textit{on-to-off} transitions on $[t_{\tilde{k}},t]$. Moreover, for any $t_k \geqslant t_{\tilde{k}} > T_1$, we have $t_{k+1} - t_k \leqslant \Bar{\Delta}$ due to (\ref{align:barDelta-II}) in Lemma \ref{lemma:barDelta}. Therefore, the last inequality in (\ref{align:|Xi~|_upper-bound}) is true. Based on (\ref{align:|Xi~|_upper-bound}), we further have
        \begin{align*}
            \left\lvert \Tilde{\Xi}(0,t) \right \rvert
            &\leqslant t_{\tilde{k}} + \lvert \Xi(0,t) \rvert + \left(1 + n_\xi (0,t) \right) \Bar{\Delta}.
        \end{align*}
        In view of Proposition \ref{prop:interior}, $\inf\mathcal{D}(\xi) + \epsilon_2$ and $\inf\mathcal{F}(\xi) + \epsilon_2$ are, respectively, duration-bound and frequency-bound of $\xi$, where $\epsilon_2$ is given in Lemma \ref{lemma:barDelta}. Then, combining the inequality above with Definition \ref{def:bounds}, we obtain
        \begin{align*}
            \left\lvert \Tilde{\Xi}(0,t) \right \rvert
            &\leqslant t_{\tilde{k}} + \eta_d + \Bar{\Delta} (1+\eta_f) \nonumber\\
            &\qquad + \left(\inf\mathcal{D}(\xi) + \epsilon_2 + \Bar{\Delta} ( \inf\mathcal{F}(\xi)  + \epsilon_2 ) \right)t
        \end{align*}
        and
        \begin{align*}
            \left\lvert \Tilde{\Theta}(0,t) \right \rvert &= t - \left\lvert \Tilde{\Xi}(0,t) \right \rvert \nonumber\\
            &\geqslant -(t_{\tilde{k}} + \eta_d + \Bar{\Delta} (1+\eta_f)) \nonumber\\
            &\quad + \Big[1 - \left(\inf\mathcal{D}(\xi) + \epsilon_2 + \Bar{\Delta} ( \inf\mathcal{F}(\xi)  + \epsilon_2 ) \right) \Big]t
        \end{align*}
        for any $t > t_{\tilde{k}}$.
        Hence, (\ref{align:V<=exp}) further implies
        \begin{align} \label{align:V<=exp_inf}
            V_i (t) &\leqslant e^{-2\Big[\tilde{\alpha}_i - ( \tilde{\alpha}_i + \beta ) \left(\inf\mathcal{D}(\xi) + \epsilon_2 + \Bar{\Delta} (\inf\mathcal{F}(\xi)  + \epsilon_2) \right) \Big] t} \nonumber\\
            &\qquad \times e^{2( \tilde{\alpha}_i + \beta ) \left( t_{\tilde{k}} + \eta_d + \Bar{\Delta} (1+\eta_f) \right)} V_i (0) \nonumber\\
            &= e^{-2\left[\tilde{\alpha}_i - ( \tilde{\alpha}_i + \beta ) \tilde{B}_d (K_i) \right] t} \times e^{2( \tilde{\alpha}_i + \beta ) \left( t_{\tilde{k}} + \eta_d + \Bar{\Delta} (1+\eta_f) \right)} V_i (0) \nonumber\\
            &= \Big( e^{2( \tilde{\alpha}_i + \beta ) \left( t_{\tilde{k}} + \eta_d + \Bar{\Delta} (1+\eta_f) \right)} \Big) V_i (0) e^{-2 \zeta t},\; \forall\, t > t_{\tilde{k}},
        \end{align}
        where the first equality follows from (\ref{align:barDelta-I}), and the second equality is because
        $$\tilde{B}_d(K_i) \coloneqq \frac{(1-q) \alpha(K_i) - \zeta}{(1-q) \alpha(K_i) + \beta} = \frac{\tilde{\alpha}_i - \zeta}{\tilde{\alpha}_i + \beta}.$$
        Let us denote
        $$C = \left( e^{ \left( \zeta + \beta \right) t_{\tilde{k}}} + e^{(\tilde{\alpha}_i + \beta) ( t_{\tilde{k}} + \eta_d + \Bar{\Delta} (1+\eta_f) )} \right) \sqrt{\frac{\lambda_{\max}(P_i)}{\lambda_{\min}(P_i)}}.$$
        Then, by (\ref{align:V<=exp_finite}) and (\ref{align:V<=exp_inf}), we arrive at
        \begin{align*}
            V_i (t) &\leqslant \frac{\lambda_{\min}(P_i)}{\lambda_{\max}(P_i)} C^2 V_i (0) e^{-2 \zeta t},
        \end{align*}
        which implies
        \begin{align*}
            \|x(t)\| &\leqslant C \|x(0)\| e^{-\zeta t}.
        \end{align*}
        Hence, system (\ref{align:LTI}) achieves exponential stabilization with a decay rate $\zeta$. The proof is completed. \hfill $\blacksquare$

\subsection{How to determine the integer \texorpdfstring{$i_k$}{i\_k} in (\ref{align:Kk_varyingK})} \label{appendix:ik}
\begin{figure}[ht]
    \centering
    \includegraphics[width=0.95\linewidth]{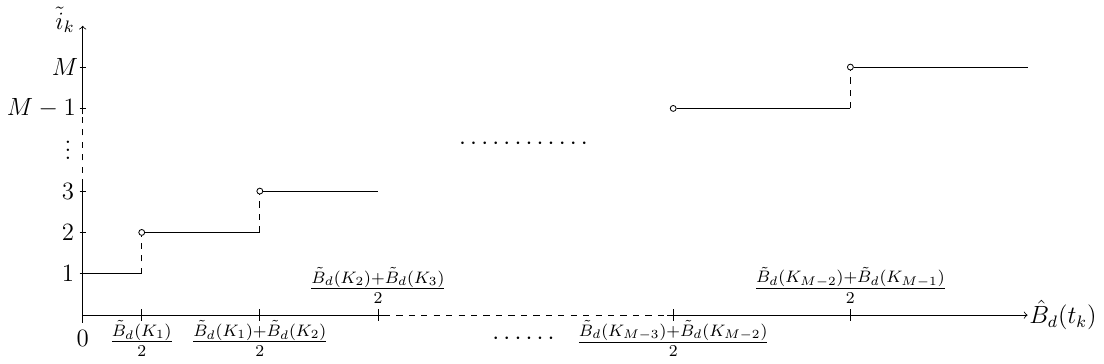}
    \caption{The relationship between $\tilde{i}_k$ and $\hat{B}_d (t_k)$ determined by (\ref{align:tildei_k}).}
    \makeatletter
    \protected@edef\@currentlabel{\thefigure}
    \makeatother
    \label{fig:tilde_ik}
\end{figure}

To determine $i_k$, we need to first introduce an intermediate variable, $\tilde{i}_k$, as follows:
\begin{align} \label{align:tildei_k}
    &\tilde{i}_k = \nonumber\\
    &\left\{
        \begin{array}{ll}
            M, \text{ if } \hat{B}_d (t_k) > \frac{1}{2} \left( \tilde{B}_d(K_{M-1}) + \tilde{B}_d(K_M) \right), \\
            1, \text{ if }\hat{B}_d (t_k) \leqslant \frac{1}{2}\tilde{B}_d(K_1), \\
            \min \left\{i \mid \hat{B}_d (t_k) \leqslant \frac{1}{2} \left( \tilde{B}_d(K_{i-1}) + \tilde{B}_d(K_i) \right) \right\},\text{ else}.
        \end{array}
    \right.
\end{align}
Here, $\tilde{B}_d(K_i)$ for each $i = 1,\cdots, M$ is given by (\ref{align:range_of_xi}), and $\hat{B}_d (t)$ is given by (\ref{align:hatBd}). Fig. \ref{fig:tilde_ik} is an illustration of (\ref{align:tildei_k}).
Clearly, $\tilde{i}_k$ is a function of $\hat{B}_d (t_k)$.
Based on this $\tilde{i}_k$, we let $i_k$ in (\ref{align:Kk_varyingK}) be determined as
\begin{align} \label{align:i_k}
    i_k = \left\{
        \begin{array}{ll}
            1, & \text{if } k = 0,\\
            i_{k-1}, & \text{if } k \geqslant 1 \text{ and } \tilde{i}_{k} = i_{k-1} - 1, \\
            \tilde{i}_{k}, & \text{else}.
        \end{array}
    \right.
\end{align}
Then, $i_k$ is a function of $\hat{B}_d (t_k)$ because $i_{k-1}$ and $\tilde{B}_d (K_i)$ are known constants when $t = t_k$ (it is easy to prove that $\Delta_k \left(\hat{B}_d (t_k), \hat{B}_f (t_k)\right)$ in (\ref{align:Deltak_Kk}) is always positive, so $t_k > t_{k-1}$, and $i_{k-1}$ is known when $t = t_k$).
Notably, (\ref{align:i_k}) implies that $i_k \in \{ \tilde{i}_{k},\,\tilde{i}_{k} + 1\}$ hold for any $k\geqslant 1$, and thus
$\tilde{B}_d(K_{i_k}) \geqslant \tilde{B}_d(K_{\tilde{i}_k})$
is always true. In addition, if $\hat{B}_d (t_k) < \tilde{B}_d (K_M)$, then (\ref{align:tildei_k}) further implies
$\tilde{B}_d(K_{i_k}) \geqslant \tilde{B}_d(K_{\tilde{i}_k}) > \hat{B}_d (t_k)$.

\subsection{Proof of Theorem \ref{theorem:ik_varyingK}} \label{appendix:proof_Theo_ik}
    There are two cases to be discussed:
    \begin{itemize}
        \item[(1)] $\# \xi = N^\ast < \infty$;
        \item[(2)] $\xi$ is an infinite DoS sequence.
    \end{itemize}
    For clarity, we consider these two cases separately.

\subsubsection{Proof for case (1)}
    In this case, there are no more than $(N^\ast + 2) M$ possible values of $\Delta_k \left(\hat{B}_d (t_k), \hat{B}_f (t_k)\right)$ in (\ref{align:Deltak_Kk}), and all these values are positive. Thus, (\ref{align:Kk_underlineDelta}) holds with
    $$\underline{\Delta} = \min_{k \in \mathbb{N}_0} \left\{\Delta_k \right\} > 0,$$
    and $t_k \rightarrow +\infty$ as $k \rightarrow \infty$.
    
    Next, we prove 2) in the theorem. Since $\# \xi = N^\ast$, there is no attack when $t \geqslant h_{N^\ast} + \tau_{N^\ast}$. Thus, if we take $k_0$ in 2) to be the minimum integer satisfying $k_0 \geqslant 1$ and $t_{k_0} > h_{N^\ast} + \tau_{N^\ast}$ (such a $k_0$ must be finite because $t_k \rightarrow +\infty$), then
    (\ref{align:tildei_k}) implies
    \begin{align} \label{align:finite_k0}
        \tilde{i}_k = \tilde{i}_{k_0},\quad \forall \, k \geqslant k_0.
    \end{align}
    We claim that (\ref{align:finite_k0}) implies $i_{k+1} = i_k$ for any $k \geqslant k_0$. Otherwise, for some $k \geqslant k_0 \geqslant 1$ we have $i_{k+1} \neq i_k$ and $\tilde{i}_{k+1} = \tilde{i}_k$. Then, according to the second and the third lines of (\ref{align:i_k}), there must hold
    $$i_{k+1} = \tilde{i}_{k+1} = \tilde{i}_k \neq i_k.$$
    By applying (\ref{align:i_k}) again, $\tilde{i}_k \neq i_k$ implies
    $$i_k = i_{k-1} = \tilde{i}_k + 1 = \tilde{i}_{k+1} + 1,$$
    where the last equality follows from (\ref{align:finite_k0}). This, however, means $i_{k+1} = i_k$ in view of the second line of (\ref{align:i_k}), which is a contradiction. Therefore, (\ref{align:finite_k0}) yields
    $$K_{i_k} = K_{i_{k_0}},\quad \forall \, k \geqslant k_0.$$
    Furthermore, since $\# \xi < \infty$, we have
    $$\inf \mathcal{D}(\xi) = \inf \mathcal{F}(\xi) = 0 < \tilde{B}_d(K_1) \leqslant \tilde{B}_d(K_{i_{k_0}})$$
    due to Assumption \ref{assum:not_edge}. This proves 2) in the theorem.

    As for 3), let us consider $T_0 = t_{k_0} > h_{N^\ast} + \tau_{N^\ast}$. Since $\# \xi = N^\ast$, there is no attack when $t \geqslant T_0$. Hence, 3)-a) is always true. The proof is completed for case (1).

    \subsubsection{Proof for case (2)} \label{appendix:Theo_ik_infinite}
    We first prove the statement 1). It follows from Theorem \ref{theo:improved_estimation}, Assumption \ref{assum:not_edge} and (\ref{align:range_of_xi_Kk}) that
    \begin{align} \label{align:limit_hatBd_Kk}
        \lim_{t\rightarrow +\infty} \hat{B}_d (t) = \inf\mathcal{D}(\xi) < \tilde{B}_d(K_M)
    \end{align}
    and
    \begin{align} \label{align:limit_hatBf_Kk}
        \lim_{t\rightarrow +\infty} \hat{B}_f (t) = \inf\mathcal{F}(\xi) < +\infty.
    \end{align}
    Recalling $0<\tilde{B}_d(K_1) < \tilde{B}_d(K_2) < \cdots < \tilde{B}_d(K_M)$, (\ref{align:limit_hatBd_Kk}) implies
    \begin{align*}
        \epsilon_3
        &\coloneqq \min_{i=2,\cdots,M}
        \left\{ 
        \frac{\tilde{B}_d(K_M) - \inf\mathcal{D}(\xi)}{2},\, \frac{\tilde{B}_d(K_1)}{2},\right. \\
        &\qquad \qquad \qquad \qquad \qquad \qquad \left.\frac{\tilde{B}_d(K_i) - \tilde{B}_d(K_{i-1})}{2}
        \right\} > 0.
    \end{align*}
    According to (\ref{align:tildei_k}), (\ref{align:i_k}), (\ref{align:limit_hatBd_Kk}) and (\ref{align:limit_hatBf_Kk}), there exists a finite $T^\ast \geqslant 0$ that satisfies $\hat{B}_f (t_k) < \inf \mathcal{F}(\xi) + \delta,\; \forall \, t_k \geqslant T^\ast$ and
        $$\tilde{B}_d(K_{i_k}) - \hat{B}_d (t_k) \geqslant \tilde{B}_d(K_{\tilde{i}_k}) - \hat{B}_d (t_k) \geqslant \epsilon_3,\quad \forall \, t_k \geqslant T^\ast.$$
    Hence, for any $t_k \geqslant T^\ast$, there holds
    \begin{align*}
    \Delta_k &\geqslant \min\left\{
        \frac{\epsilon_3}{\inf \mathcal{F}(\xi) + 2 \delta},\, \varrho_1,\,\varrho_2,\cdots,\varrho_M
        \right\} > 0
    \end{align*}
    according to (\ref{align:Deltak_Kk}) and (\ref{align:limit_hatBf_Kk}). On the other hand, for $t_k \in [0,T^\ast]$, there are finitely many positive values of $\Delta_k$ determined by (\ref{align:Deltak_Kk}). Consequently,
    $$\underline{\Delta} \coloneqq \inf_{t_k \in [0,+\infty)} \left\{\Delta_k \right\}$$
    is positive, and the statement 1) is proved.

    Next, we prove the statement 2). In view of (\ref{align:Kk_underlineDelta}), we have $t_k \rightarrow +\infty$ as $k \rightarrow \infty$. Hence,
    \begin{align} \label{align:limit_hatBd(tk)_Kk}
        \lim_{k\rightarrow\infty} \hat{B}_d (t_k) = \inf\mathcal{D}(\xi).
    \end{align}
    There are two possible cases for $\inf\mathcal{D}(\xi)$:
    \begin{itemize}
        \item \textbf{Case 1:}
        $\inf\mathcal{D}(\xi) \notin \left\{ \frac{\tilde{B}_d(K_1)}{2}, \frac{1}{2}\left(\tilde{B}_d(K_1) + \tilde{B}_d(K_2)\right), \cdots, \right.$
            $\left. \frac{1}{2} \left( \tilde{B}_d(K_{M-2}) + \tilde{B}_d(K_{M-1}) \right)\right\}$;
        \item \textbf{Case 2:} $\inf\mathcal{D}(\xi) \in \left\{ \frac{\tilde{B}_d(K_1)}{2}, \frac{1}{2}\left(\tilde{B}_d(K_1) + \tilde{B}_d(K_2)\right), \cdots, \right.$
            $\left. \frac{1}{2} \left( \tilde{B}_d(K_{M-2}) + \tilde{B}_d(K_{M-1}) \right)\right\}$.
    \end{itemize}
    
    For \textbf{Case 1},
    according to (\ref{align:tildei_k}) and (\ref{align:limit_hatBd(tk)_Kk}), we can find a sufficiently large $k_0\geqslant1$ such that
    \begin{align} \label{align:case1_k0}
        \tilde{i}_k = \tilde{i}_{k_0} = i,\quad \forall \, k \geqslant k_0.
    \end{align}
    Here,
    \begin{align*}
        i = \left\{
            \begin{array}{ll}
                M, \quad \text{if } \frac{\tilde{B}_d(K_{M-1}) + \tilde{B}_d(K_M)}{2} < \inf \mathcal{D}(\xi) < \tilde{B}_d(K_M) , \\
                1, \quad \text{if } \inf \mathcal{D}(\xi) < \frac{\tilde{B}_d(K_1)}{2}, \\
                \min \left\{j \geqslant 2 \mid \inf \mathcal{D}(\xi) < \frac{\tilde{B}_d(K_{j}) + \tilde{B}_d(K_{j-1})}{2} \right\}, \; \text{else}.
            \end{array}
        \right.
    \end{align*}
    From the above definition of $i$, it is easy to conclude
    \begin{align} \label{align:case1_inf<L}
    \inf \mathcal{D}(\xi) < \tilde{B}_d(K_i).
    \end{align}
    In addition, by applying the same reasoning below (\ref{align:finite_k0}), we have $K_{i_k} = K_{i_{k_0}}$ for any $k \geqslant k_0$.
    In addition, (\ref{align:i_k}) implies $i_k \geqslant \tilde{i}_k$ for all $k \geqslant 1$. Then, for any $k \geqslant k_0$, we have
        $$\tilde{B}_d(K_{i_k}) = \tilde{B}_d(K_{i_{k_0}}) \geqslant \tilde{B}_d(K_{\tilde{i}_{k_0}}) = \tilde{B}_d(K_i) > \inf\mathcal{D}(\xi)$$
    according to (\ref{align:case1_k0}) and (\ref{align:case1_inf<L}).

    For \textbf{Case 2}, $\tilde{i}_k$ might not converge, but (\ref{align:tildei_k}) implies a sufficiently large $k_1 \geqslant 1$ such that
    \begin{align} \label{align:case2_k1}
        \tilde{i}_k \in \{i,\,i+1\},\quad \forall \, k \geqslant k_1.
    \end{align}
    Here,
    \begin{align*}
        i = \left\{
        \begin{array}{ll}
            1, & \text{if } \inf \mathcal{D}(\xi) = \frac{\tilde{B}_d(K_1)}{2}, \\
            j \in \{2,\cdots,M-1\}, & \text{if } \inf \mathcal{D}(\xi) = \frac{\tilde{B}_d(K_{j-1}) + \tilde{B}_d(K_j)}{2}
        \end{array}
        \right.
    \end{align*}
    From the above definition of $i$, it is easy to see $\inf \mathcal{D}(\xi) < \tilde{B}_d(K_i)$.
    Assume by contradiction that $i_k$ does not converge. Then, the value of $\tilde{i}_k$ changes for infinitely many times (otherwise, a $k_0$ can be found to satisfy (\ref{align:case1_k0}), implying $i_k = i_{k_0},\,\forall \, k\geqslant k_0$). Hence, in view of (\ref{align:case2_k1}), there exists a $k_0 \geqslant k_1 + 1 \geqslant 2$ that satisfies
    \begin{align} \label{align:case2_k0}
        \tilde{i}_{k_0} = i+1 \text{ and } \tilde{i}_{k_0 - 1} = i.
    \end{align}
    Since $k_0 - 1 \geqslant 1$, (\ref{align:i_k}) and (\ref{align:case2_k0}) imply 
    $$i_{k_0 - 1} - 1 \leqslant \tilde{i}_{k_0 - 1} = i < \tilde{i}_{k_0} \text{ (namely } \tilde{i}_{k_0} \neq i_{k_0 - 1} - 1 \text{)}.$$
    Thus, according to the second and the third lines of (\ref{align:i_k}),
    $$i_{k_0} = \tilde{i}_{k_0} = i+1.$$
    This, together with (\ref{align:i_k}) and (\ref{align:case2_k1}), implies
    $$i_k = i_{k_0} = i + 1, \quad \forall \, k\geqslant k_0,$$
    which contradicts our assumption. Hence, $K_{i_k} = K_{i_{k_0}}$ for some $k_0 \geqslant k_1$ and for any $k \geqslant k_0$. Moreover, (\ref{align:case2_k1}) implies
    $$i_{k_0} \geqslant \tilde{i}_{k_0} \geqslant i$$
    and, consequently,
    $$
        \inf\mathcal{D}(\xi) < \tilde{B}_d(K_i) \leqslant \tilde{B}_d(K_{i_{k_0}}).
    $$
    The statement 2) is proved.

    Finally, we prove the statement 3).
    Due to (\ref{align:limit_hatBd_Kk}), (\ref{align:limit_hatBf_Kk}) and the statement 2), there exists a finite $T_1 \geqslant t_{k_0} > 0$, such that
    \begin{align} \label{align:hatBd_T1_Kk}
         \inf\mathcal{D}(\xi) - \epsilon_2 < \hat{B}_d (t_k) < \tilde{B}_d(K_{i_{k_0}})
    \end{align}
    and
    \begin{align} \label{align:hatBf_T1_Kk}
        \inf\mathcal{F}(\xi) - \epsilon_2 < \hat{B}_f (t_k)
    \end{align}
    hold for any $t_k \geqslant T_1$.
    If $t_k \notin \Xi(0,+\infty)$ holds for any $t_k \geqslant T_1$, then 3)-a) holds with $T_0 = T_1$. Otherwise, there exists at least one $t_k \in \Xi(T_1,+\infty)$.
    Since $T_1 \geqslant t_{k_0}$ and we have proved $i_k = i_{k_0}$ for all $k \geqslant k_0$, there holds
    \begin{align*}
        \tilde{B}_d(K_{i_{k_0}}) &= \hat{B}_d (t_k) + \Delta_k \times \left(\hat{B}_f (t_k) + \delta \right),\, \forall \, t_k \in \Xi(T_1, +\infty)
    \end{align*}
    according to (\ref{align:Deltak_Kk}). Combining this with (\ref{align:hatBd_T1_Kk}) and (\ref{align:hatBf_T1_Kk}), we arrive at
    \begin{align*}
        \tilde{B}_d(K_{i_{k_0}}) 
        &> \inf\mathcal{D}(\xi) - \epsilon_2 + \Delta_k \times \left( \inf\mathcal{F}(\xi) + \delta - \epsilon_2 \right) \\
        &= \inf \mathcal{D}(\xi) + \epsilon_2 + \Delta_k \times (\inf \mathcal{F}(\xi) + \epsilon_2) \\
        &\qquad + \Delta_k \times (\delta - 2\epsilon_2) - 2\epsilon_2,\; \forall \, t_k \in \Xi(T_1, +\infty).
    \end{align*}
    Since $\epsilon_2 \coloneqq \frac{\underline{\Delta}}{4(1+\underline{\Delta})} \delta < \frac{\delta}{2}$ and $\Delta_k \geqslant \underline{\Delta} > 0$, this further implies
    \begin{align*}
        \tilde{B}_d(K_{i_{k_0}})
        &> \inf \mathcal{D}(\xi) + \epsilon_2 + \Delta_k \times (\inf \mathcal{F}(\xi) + \epsilon_2) \nonumber \\
        &\qquad + \underline{\Delta} \left( 1 - \frac{\underline{\Delta}}{2(1+\underline{\Delta})} \right)\delta - \frac{\underline{\Delta}}{2(1+\underline{\Delta})}\delta \nonumber \\
        &> \inf \mathcal{D}(\xi) + \epsilon_2 + \Delta_k \times (\inf \mathcal{F}(\xi) + \epsilon_2), \nonumber \\
        &\qquad \qquad \qquad \qquad \qquad \qquad \forall\, t_k \in \Xi(T_1, +\infty).
    \end{align*}
    Thus, the $\Bar{\Delta}$ satisfying (\ref{align:barDelta-I-Kk}) exists, and it also satisfies (\ref{align:barDelta-II-Kk}). The proof is completed. \hfill $\blacksquare$

\subsection{Proof of Theorem \ref{theorem:Kk}} \label{appendix:proof_Theo3}
The proof is based on the following lemma.
\begin{lemma} \label{lemma:D+V_Kk}
    Let all conditions in Theorem \ref{theorem:Kk} be satisfied. Then, for any $t_k \notin \Xi(0,+\infty)$, there holds
    \begin{align} \label{align:D+V<=-alphaV_Kk}
        D^+ V_{i_k} (t) \leqslant -2\tilde{\alpha}_{i_k} V_{i_k}(t),\; \forall\, t \in [t_k, t_{k+1}),
    \end{align}
    where $i_k$ is given by (\ref{align:tildei_k}) and (\ref{align:i_k}), $\tilde{\alpha}_i = (1-q) \alpha(K_i)$, and $V_i(t) = x^{\trans}(t) P_i x(t)$.
    In addition, for any $t_k \in \Xi(0,+\infty)$ and any $i \in \{1,\cdots,M\}$, there holds
    \begin{align} \label{align:D+V<=-betaV_Kk}
        D^+ V_{i} (t) \leqslant 2\beta V_{i} (t),\; \forall\, t \in [t_k, t_{k+1}).
    \end{align}
\end{lemma}
The proof of Lemma \ref{lemma:D+V_Kk} is quite similar to Lemma \ref{lemma:D+V}, and is omitted to avoid repetition.

Now, we proceed the proof of Theorem \ref{theorem:Kk}. There are two  cases to be discussed:
\begin{itemize}
    \item[(1)] $\#\xi = N^\ast < +\infty$;
    \item[(2)] $\#\xi = \infty$.
\end{itemize}
For clarity, we consider these two cases separately.

\subsubsection{Proof for case (1)}
In this case, there are no more than $(N^\ast + 2)M$ possible values of $\Delta_k\left(\hat{B}_d (t_k), \hat{B}_f (t_k)\right)$ in (\ref{align:Deltak_Kk}), and all of these values are positive. Hence, $t_k \rightarrow +\infty$, and we can find a finite integer $k_0$ such that $t_{k_0} \in ( h_{N^\ast}+\tau_{N^\ast}, +\infty)$. Clearly, all sampling instants after this $t_{k_0}$ are free from DoS attacks. Moreover, since $\hat{B}_d (t)$ holds a constant for $t \geqslant h_{N^\ast}+\tau_{N^\ast}$, we have
    $$i_k \equiv i_{k_0},\quad \forall \, k \geqslant k_0.$$
    Then, Lemma \ref{lemma:D+V_Kk} implies
    \begin{align} \label{align:V<=exp_finite_attack_1}
        V_{i_{k_0}} (t) \leqslant V_{i_{k_0}} (t_{k_0}) e^{-2\tilde{\alpha}_{i_{k_0}} \left( t-t_{k_0} \right)}, \; \forall \, t\geqslant t_{k_0}.
    \end{align}
    To analyze for $t \in [0,t_{k_0}]$, let us denote
    \begin{align} \label{align:Psi}
        \Psi \coloneqq \max_{\substack{i \neq j \\ i,j =1,\cdots,M}} \left\{ \frac{\lambda_{\max}(P_i)}{\lambda_{\min}(P_j)} \right\} \geqslant 1.
    \end{align}
    Then, for any $k = 0,1,\cdots, k_0 - 1$, Lemma \ref{lemma:D+V_Kk} yields
    \begin{align*}
        V_{i_{k_0}} (t) &\leqslant \Psi V_{i_k} (t) \leqslant \Psi e^{2 \beta (t-t_k)} V_{i_k} (t_k) \nonumber\\
        &\leqslant \Psi^2 e^{2 \beta (t-t_k)} V_{i_{k-1}} (t_k) \leqslant \Psi^2 e^{2 \beta (t-t_{k-1})} V_{i_{k-1}} (t_{k-1}) \nonumber\\
        &\leqslant \cdots \cdots \leqslant \Psi^{k+1} e^{2 \beta t} V_{i_0}(0),\quad \forall \, t \in [t_k,t_{k+1}).
    \end{align*}
    This further implies
    \begin{align} \label{align:V<=exp_finite_attack_2}
        V_{i_{k_0}} (t) &\leqslant \Psi^{k_0} V_{i_0}(0) e^{2 \beta t_{k_0}},\; \forall \, t \in [0,t_{k_0}].
    \end{align}
    Since both $k_0$ and $t_{k_0}$ are finite,  we can conclude the exponential stabilization according to (\ref{align:V<=exp_finite_attack_1}) and (\ref{align:V<=exp_finite_attack_2}).

\subsubsection{Proof for case (2)}
In this case, we use Theorem \ref{theorem:ik_varyingK} to facilitate the proof. If 3)-b) in Theorem \ref{theorem:ik_varyingK} does not hold, then 3)-a) must hold. As a result, (\ref{align:D+V<=-alphaV_Kk}) is true for all $t_k \geqslant T_0$, and the proof becomes similar to that in case (1).

If 3)-b) in Theorem \ref{theorem:ik_varyingK} holds, we consider the finite $k_0$ and $T_1$ given by Theorem \ref{theorem:ik_varyingK}. According to 1) in Theorem \ref{theorem:ik_varyingK}, there must exist a finite integer $\tilde{k} \geqslant k_0$ such that
$t_{\tilde{k}} \in (T_1,+\infty)$.
Since $i_k \equiv i_{k_0}$ for all $k \geqslant \tilde{k} \geqslant k_0$,
we have
\begin{align} \label{align:V<=exp_Kk}
    V_{i_{k_0}} (t) &\leqslant e^{-2\tilde{\alpha}_{i_{k_0}} \left\lvert \Tilde{\Theta}(t_{\tilde{k}},t) \right \rvert + 2\beta \left\lvert \Tilde{\Xi}(t_{\tilde{k}},t) \right \rvert} V_{i_{k_0}} (t_{\tilde{k}}),\; \forall \, t \geqslant t_{\tilde{k}}
\end{align}
according to Lemma \ref{lemma:D+V_Kk}. Here, the notations $\Tilde{\Xi}(\tau,s)$ and $\Tilde{\Theta}(\tau,s)$ are given by (\ref{align:tildeXi}) and (\ref{align:tildeTheta}), respectively. Similar to (\ref{align:|Xi~|_upper-bound}), the term $\left\lvert \Tilde{\Xi}(t_{\tilde{k}},t) \right \rvert$ can be estimated as
\begin{align*}
    \left\lvert \Tilde{\Xi}(t_{\tilde{k}},t) \right \rvert &\leqslant \lvert \Xi(t_{\tilde{k}},t) \rvert + (1+n_\xi (t_{\tilde{k}},t) ) \Bar{\Delta},\; \forall \, t > t_{\tilde{k}},
\end{align*}
where $\Bar{\Delta}$ is given by 3) in Theorem \ref{theorem:ik_varyingK}. This further implies
\begin{align*}
            \left\lvert \Tilde{\Xi}(t_{\tilde{k}},t) \right \rvert
            &\leqslant \eta_d + \Bar{\Delta} (1+\eta_f) \nonumber\\
            &\qquad + \left(\inf\mathcal{D}(\xi) + \epsilon_2 + \Bar{\Delta} \left(\inf\mathcal{F}(\xi)  + \epsilon_2\right) \right)t
        \end{align*}
        and
        \begin{align*}
            \left\lvert \Tilde{\Theta}(t_{\tilde{k}},t) \right \rvert &= t - t_{\tilde{k}} - \left\lvert \Tilde{\Xi}(t_{\tilde{k}},t) \right \rvert \nonumber\\
            &\geqslant -(t_{\tilde{k}} + \eta_d + \Bar{\Delta} (1+\eta_f)) \nonumber\\
            &\qquad + \Big[1 - \left(\inf\mathcal{D}(\xi) + \epsilon_2 + \Bar{\Delta} \textcolor{blue}{(} \inf\mathcal{F}(\xi)  + \epsilon_2 \textcolor{blue}{)} \right) \Big]t
        \end{align*}
        for any $t > t_{\tilde{k}}$, where $\epsilon_2 > 0$ is given by Theorem \ref{theorem:ik_varyingK}. Taking the above two inequalities into (\ref{align:V<=exp_Kk}), we arrive at
        \begin{align} \label{align:V<=exp_infinite_Kk}
            V_{i_{k_0}} (t) &\leqslant e^{-2\left[ \tilde{\alpha}_{i_{k_0}} - \left(\tilde{\alpha}_{i_{k_0}} + \beta \right)\left(\inf\mathcal{D}(\xi) + \epsilon_2 + \Bar{\Delta} \left(\inf\mathcal{F}(\xi)  + \epsilon_2 \right) \right) \right] t }  \nonumber\\
            &\qquad \times e^{2 \tilde{\alpha}_{i_{k_0}} t_{\tilde{k}} + 2 \left( \tilde{\alpha}_{i_{k_0}} + \beta \right) \left( \eta_d + \Bar{\Delta} (1+\eta_f) \right)}V_{i_{k_0}} (t_{\tilde{k}})\textcolor{red}{,}\nonumber \\
            &= e^{-2\left[ \tilde{\alpha}_{i_{k_0}} - \left(\tilde{\alpha}_{i_{k_0}} + \beta \right) \tilde{B}_d (K_{i_{k_0}}) \right] t }  \nonumber\\
            &\qquad \times e^{2 \tilde{\alpha}_{i_{k_0}} t_{\tilde{k}} + 2 \left( \tilde{\alpha}_{i_{k_0}} + \beta \right) \left( \eta_d + \Bar{\Delta} (1+\eta_f) \right)}V_{i_{k_0}} (t_{\tilde{k}})\textcolor{red}{,}\nonumber \\
            &= \left( e^{2 \tilde{\alpha}_{i_{k_0}} t_{\tilde{k}} + 2 \left( \tilde{\alpha}_{i_{k_0}} + \beta \right) \left( \eta_d + \Bar{\Delta} (1+\eta_f) \right)} \right) \nonumber\\
            &\quad \times V_{i_{k_0}}(t_{\tilde{k}}) e^{-2 \zeta t}, \qquad \forall \, t \geqslant t_{\tilde{k}},
        \end{align}
        In addition, similar to (\ref{align:V<=exp_finite_attack_2}), we have
        \begin{align} \label{align:V<=exp_finite_Kk}
            V_{i_{k_0}}(t) \leqslant \Psi^{k_0} e^{2\beta t_{\tilde{k}}} V_{i_0} (0),\quad \forall \, t \in [0,t_{\tilde{k}}],
        \end{align}
        where $\Psi$ is given by (\ref{align:Psi}). Since both $\tilde{k}$ and $t_{\tilde{k}}$ are finite, (\ref{align:V<=exp_infinite_Kk}) and (\ref{align:V<=exp_finite_Kk}) imply the exponential stabilization. The proof is completed. \hfill $\blacksquare$


\bibliographystyle{ieeetr}
\bibliography{defense}

\begin{thebibliography}{10}

\bibitem{Dorf_Bishop_Modern}
R.~C. Dorf and R.~H. Bishop, {\em Modern Control Systems}.
\newblock Pearson, 2022.

\bibitem{FBullo_attack_tac2013}
F.~Pasqualetti, F.~Dörfler, and F.~Bullo, ``Attack detection and identification in cyber-physical systems,'' {\em IEEE Transactions on Automatic Control}, vol.~58, no.~11, pp.~2715--2729, 2013.

\bibitem{FengGang_DoS_TCYB2019}
D.~Zhang, L.~Liu, and G.~Feng, ``Consensus of heterogeneous linear multiagent systems subject to aperiodic sampled-data and {DoS} attack,'' {\em IEEE Transactions on Cybernetics}, vol.~49, no.~4, pp.~1501--1511, 2019.

\bibitem{LShi_Optimal_DoS_tac2015}
H.~Zhang, P.~Cheng, L.~Shi, and J.~Chen, ``Optimal denial-of-service attack scheduling with energy constraint,'' {\em IEEE Transactions on Automatic Control}, vol.~60, no.~11, pp.~3023--3028, 2015.

\bibitem{Zargar_DoS-Survey_2013}
S.~T. Zargar, J.~Joshi, and D.~Tipper, ``A survey of defense mechanisms against distributed denial of service \text{(DDoS)} flooding attacks,'' {\em IEEE Communications Surveys \& Tutorials}, vol.~15, no.~4, pp.~2046--2069, 2013.

\bibitem{Persis_DoS_tac2015}
C.~De~Persis and P.~Tesi, ``Input-to-state stabilizing control under denial-of-service,'' {\em IEEE Transactions on Automatic Control}, vol.~60, no.~11, pp.~2930--2944, 2015.

\bibitem{YSun_arxiv}
Y.~Sun, J.~Lu, D.~W.~C. Ho, and L.~Li, ``Real-time estimation of {DoS} duration and frequency for security control,'' {\em IEEE Transactions on Automatic Control}, vol.~70, no.~8, pp.~5052--5065, 2025.

\bibitem{NiuMF_DoS_tac2025}
M.~Niu, G.~Wen, W.~X. Zheng, and Q.~Ge, ``Event-triggered distributed hierarchical secure estimation under {DoS} attacks,'' {\em IEEE Transactions on Automatic Control (Early Access)}, 2025.

\bibitem{YueD_DoS_survey_auto2025}
D.~Yue, C.~Deng, and Q.-L. Han, ``Distributed resilient optimization control for uncertain nonlinear mass under {DoS} attacks,'' {\em Automatica}, vol.~173, p.~111997, 2025.

\bibitem{WXu_distributedDoS_tcyb2020}
W.~Xu, G.~Hu, D.~W.~C. Ho, and Z.~Feng, ``Distributed secure cooperative control under denial-of-service attacks from multiple adversaries,'' {\em IEEE Transactions on Cybernetics}, vol.~50, no.~8, pp.~3458--3467, 2020.

\bibitem{FengS_MAS_DoS_auto2024}
S.~Feng, M.~Ran, B.~Zhang, L.~Xie, and S.~Xu, ``The bottleneck and ceiling effects in quantized tracking control of heterogeneous multi-agent systems under {DoS} attacks,'' {\em Automatica}, vol.~160, p.~111424, 2024.

\bibitem{FengS_consensusDoS_TCNS2024}
S.~Feng, M.~Ran, H.~Ishii, and S.~Xu, ``Dynamic quantized consensus under {DoS} attacks: Towards a tight zooming-out factor,'' {\em IEEE Transactions on Control of Network Systems}, vol.~11, no.~1, pp.~340--352, 2024.

\bibitem{XieX_learning_DoS_TIFS2024}
J.~Liu, Y.~Dong, L.~Zha, X.~Xie, and E.~Tian, ``Reinforcement learning-based tracking control for networked control systems with {DoS} attacks,'' {\em IEEE Transactions on Information Forensics and Security}, vol.~19, pp.~4188--4197, 2024.

\bibitem{DengC_DoS_Learning_TNN2024}
C.~Deng, X.-Z. Jin, Z.-G. Wu, and W.-W. Che, ``Data-driven-based cooperative resilient learning method for nonlinear mass under {DoS} attacks,'' {\em IEEE Transactions on Neural Networks and Learning Systems}, vol.~35, no.~9, pp.~12107--12116, 2024.

\bibitem{HouZ_learning_periodicDoS_TSMC2022}
W.~Yu, R.~Wang, X.~Bu, Z.~Hou, and Z.~Wu, ``Resilient model-free adaptive iterative learning control for nonlinear systems under periodic {DoS} attacks via a fading channel,'' {\em IEEE Transactions on Systems, Man, and Cybernetics: Systems}, vol.~52, no.~7, pp.~4117--4128, 2022.

\bibitem{WuZG_DoS_learning_TNN2023}
Y.-S. Ma, W.-W. Che, C.~Deng, and Z.-G. Wu, ``Distributed model-free adaptive control for learning nonlinear mass under {DoS} attacks,'' {\em IEEE Transactions on Neural Networks and Learning Systems}, vol.~34, no.~3, pp.~1146--1155, 2023.

\bibitem{Rudin_MA_mcgraw-hill1976}
W.~Rudin, {\em Principles of Mathematical Analysis}.
\newblock New York: McGraw Hill, 1976.

\bibitem{HIshii_dos_quantization_tac2020}
M.~Wakaiki, A.~Cetinkaya, and H.~Ishii, ``Stabilization of networked control systems under \text{DoS} attacks and output quantization,'' {\em IEEE Transactions on Automatic Control}, vol.~65, no.~8, pp.~3560--3575, 2020.

\bibitem{random_jamming_2011}
K.~Pelechrinis, M.~Iliofotou, and S.~V. Krishnamurthy, ``Denial of service attacks in wireless networks: The case of jammers,'' {\em IEEE Communications Surveys \& Tutorials}, vol.~13, no.~2, pp.~245--257, 2011.

\bibitem{selective_jamming}
A.~Samaddar, A.~Easwaran, and R.~Tan, ``A schedule randomization policy to mitigate timing attacks in {WirelessHART} networks,'' {\em Real-Time Systems}, vol.~56, no.~4, pp.~452--489, 2020.

\bibitem{TSUNODA20083299}
H.~Tsunoda, K.~Ohta, A.~Yamamoto, N.~Ansari, Y.~Waizumi, and Y.~Nemoto, ``Detecting {DRDoS} attacks by a simple response packet confirmation mechanism,'' {\em Computer Communications}, vol.~31, no.~14, pp.~3299--3306, 2008.

\bibitem{Wonham_Pole-Assignment_TAC1967}
W.~Wonham, ``On pole assignment in multi-input controllable linear systems,'' {\em IEEE Transactions on Automatic Control}, vol.~12, no.~6, pp.~660--665, 1967.

\bibitem{Haddad_Regional_Pole_Assign_TAC1992}
W.~Haddad and D.~Bernstein, ``Controller design with regional pole constraints,'' {\em IEEE Transactions on Automatic Control}, vol.~37, no.~1, pp.~54--69, 1992.

\bibitem{TStrom_log-norm_SIAM1975}
T.~Strom, ``On logarithmic norms,'' {\em SIAM Journal on Numerical Analysis}, vol.~12, no.~5, pp.~741--753, 1975.

\bibitem{Ishii_DoS_random_tac2017}
A.~Cetinkaya, H.~Ishii, and T.~Hayakawa, ``Networked control under random and malicious packet losses,'' {\em IEEE Transactions on Automatic Control}, vol.~62, no.~5, pp.~2434--2449, 2017.

\end{thebibliography}
\end{document}